\makeatletter
\declare@file@substitution{revtex4-1.cls}{revtex4-2.cls}
\makeatother

\documentclass[twocolumn]{aastex631}
\renewcommand{\today}{September 20, 2026}

\usepackage{amsmath}
\usepackage{bm}
\usepackage{booktabs}
\usepackage{enumitem}
\usepackage{placeins}
\usepackage{tikz}
\newcommand{\kloc}{\varkappa}

\usetikzlibrary{arrows.meta,calc,decorations.pathreplacing}

\shorttitle{Sub-Alfv\'enic Velocity Condensate}
\submitjournal{ApJ}

\begin{document}

\title{Velocity Condensation in Periodic Sub-Alfv\'enic Turbulence}

\author{A. Lazarian}
\affiliation{Astronomy Department, University of Wisconsin-Madison, Madison, USA}
\email{alazarian@facstaff.wisc.edu}

\author{Jungyeon Cho}
\affiliation{Department of Astronomy and Space Science, Chungnam National University, Daejeon, Republic of Korea}
\email{jcho@cnu.ac.kr}

\begin{abstract}
Considering a periodic numerical  domain, we develop a physical model for the velocity condensate found in companion simulations of velocity-driven sub-Alfv\'enic turbulence.  A condensate forms when the box interrupts the weak MHD cascade, allowing locally quasi-two-dimensional motions to undergo inverse perpendicular transfer and accumulate at the box scale. The condensate therefore takes place for sub-Alfv\'enic turbulence.   Its growth is self-limiting.  Scale-dependent magnetic-field wandering establishes a self-sustained distribution of relative directions between the injection- and box-scale coarse-grained fields, with rms width $\sigma_{\theta,0}\sim M_A^2$, where $M_A$ is the Alfv\'en Mach number.  This natural angular dispersion is part of the stationary turbulent state and permits locally quasi-two-dimentional (Q2D) motions at different scales to remain dynamically connected.  Condensate shear changes this pre-existing inter-scale angle distribution.  Feeding is progressively reduced as the shear-induced displacement approaches its natural rms width and becomes ineffective once the displacement lies outside the range normally sampled by the turbulence. Because both the natural angular dispersion and the shear-induced displacement inherit the same sub-Alfv\'enic geometry, the arrested condensate velocity is nearly independent of Alfv\'enic Mach number in fixed box geometry.  A predominantly kinetic condensate added to an approximately Alfv\'enic three-dimensional kinetic component consequently produces kinetic energy excess and the magnetic-to-kinetic energy scaling previously reported in periodic sub-Alfv\'enic simulations.  We argue that this scaling reflects a finite-box effect and therefore does not by itself provide a basis for modifying Davis--Chandrasekhar--Fermi magnetic-field estimates in astrophysical systems.
\end{abstract}

\section{Introduction}

\label{sec:introduction}

Magnetohydrodynamic turbulence is ubiquitous in astrophysical plasmas and controls the transport of energy, momentum, magnetic flux, and energetic particles, with consequences for star formation, accretion, and reconnection \citep{Schlickeiser2002,McKeeOstriker2007,BeresnyakLazarian2019Book}. A strong magnetic field makes the cascade anisotropic, with nonlinear transfer predominantly perpendicular to the field \citep{MontgomeryTurner1981,ShebalinEtAl1983,GoldreichSridhar1995}. The scale dependent anisotropy was predicted in \citep{GoldreichSridhar1995} becoming the cornerstone of modern MHD turbulence theory known also as Goldreich-Sridhar (GS95) theory. The dynamically relevant field direction is, however, scale dependent. Field-line wandering changes the local geometry and enables fast turbulent reconnection in the Lazarian--Vishniac model \citep[hereafter LV99]{LazarianVishniac1999}. The same turbulent dynamics is related to the breakdown of classical deterministic flux freezing and its stochastic formulation in rough flows \citep{Eyink2011FluxFreezing,EyinkLazarianVishniac2011,EyinkEtAl2013}. Numerical studies in agreement with the LV99 picture recovered the GS95 scale-dependent anisotropy but only when eddies are measured relative to the local rather than global magnetic field \citep{ChoVishniac2000,MaronGoldreich2001,ChoEtAl2002,ChoLazarian2003,BeresnyakLazarian2010,Beresnyak2012,Beresnyak2014}. This distinction is important because motions with long coherence along their local field need not coincide with the exact global $k_\parallel=0$ Fourier plane. The distinction between the global and local directions of the magnetic field is critical for theory in the paper.

Slowly varying motions can behave differently from the propagating Alfv\'enic cascade. The Two-dimensional hydrodynamic turbulence exhibits an inverse kinetic-energy cascade \citep{Kraichnan1967,Leith1968,Batchelor1969,BoffettaEcke2012}. Finite periodic domains can retain the inverse-transferred energy in system-scale condensates \citep{Sommeria1986,ChertkovEtAl2007,LaurieEtAl2014,FrishmanHerbert2018}, i.e., largest scale turbulent motions. Strong-guide-field MHD also contains a dynamically important $k_\parallel=0$ sector coupled to three-dimensional Alfv\'enic turbulence \citep{Nazarenko2007,Alexakis2011,BigotGaltier2011,SchekochihinNazarenkoYousef2012,SundarEtAl2017}. \citet{Alexakis2011} demonstrated an inverse transfer of kinetic-energy to large-scale $k_\parallel=0$ velocity modes, while \citet{SundarEtAl2017} found an inverse transfer of perpendicular velocity energy for a strong guide field. These results belong to the broader class of quasi-two-dimensional turbulent systems reviewed by \citet{Alexakis2023}. The goal of this paper is therefore not establishing the existence of an inverse transfer, but finding out when it produces a persistent velocity condensate in periodically driven weak MHD turbulence.

The companion simulations of \citet{ChoLazarian2026} sharpen this problem. There we found a substantial kinetic-energy excess associated with a slowly varying velocity component and inverse transfer toward the largest scales. These results raise several questions: what fraction of the injected power enters such motions, what permits them to survive, under what conditions does their energy accumulate at the box scale, and what limits the resulting condensate? We develop a theory addressing these questions.

A broader unresolved issue is the substantial excess of kinetic over fluctuating magnetic energy reported in strongly magnetized numerical turbulence. The numerical trend can be traced to \citet{Federrath2016} and was subsequently quantified and interpreted in subsequent simulations \citep{BeattieEtAl2020,SkalidisTassis2021,SkalidisEtAl2021,BeattieEtAl2022,Skalidis2023,SkalidisEtAl2026}. Several of these studies interpret the kinetic excess as evidence for a departure from the usual Alfv\'enic kinetic--magnetic relation in sub-Alfv\'enic turbulence; this interpretation has also motivated proposed revisions of the Davis--Chandrasekhar--Fermi (DCF) magnetic-field-strength technique \citep{SkalidisTassis2021,SkalidisEtAl2021}. We study whether the velocity condensate can explain the kinetic-energy excess reported in numerical simulations. This question is important both for interpreting numerical turbulence and for magnetic-field measurements based on velocity and polarization fluctuations.

The paper is organized as follows. Section~\ref{sec:slaving_driving} defines the periodic-box geometry, the scale-dependent local magnetic frame, as well as the distinction between local Q2D motions and the global $k_\parallel=0$ plane. Section~\ref{sec:subalfvenic_background} introduces the weak-cascade length needed for the finite-box argument, and Section~\ref{sec:physical_picture} gives the physical roadmap. Section 5 develops direct Q2D supply, finite-box survival and inverse transfer. The condensate backreaction, self-arrest and relation between magnetic and kinetic energies are quantified in section 6.  The numerical testing of the physical picture are presented in section 7. We outline the relation to the earlier studies in section 8. A warning about naive interpreting 3D MHD simulations, discussion of what Alfven Mach number is useful, as well as the implications for magnetic field studies using DCF technique are presented in section 9.  The detailed derivations and limiting cases are collected in the Appendices.

\section{Periodic Box, Local Magnetic Frames, and Basic Definitions}
\label{sec:slaving_driving}

\subsection{Governing equations and scope}

%\begin{revision}
The physical argument uses the inertial-range dynamics of incompressible MHD.
To display the forcing and the terms that couple the velocity to the magnetic
field, define the magnetic field in velocity units by
$\bm{\mathcal B}\equiv\bm B/\sqrt{4\pi\rho}$.  The forced, dissipative
equations are
\begin{align}
\frac{\partial\bm v}{\partial t}
+(\bm v\!\cdot\!\bm\nabla)\bm v
&=-\bm\nabla\Pi
+(\bm{\mathcal B}\!\cdot\!\bm\nabla)\bm{\mathcal B}
+\bm f_v+\bm D_v,
\label{eq:mhd_momentum_main}\\
\frac{\partial\bm{\mathcal B}}{\partial t}
+(\bm v\!\cdot\!\bm\nabla)\bm{\mathcal B}
&=(\bm{\mathcal B}\!\cdot\!\bm\nabla)\bm v
+\bm D_B,
\label{eq:mhd_induction_main}
\end{align}
with $\bm\nabla\!\cdot\!\bm v=\bm\nabla\!\cdot\!\bm{\mathcal B}=0$.
Here $\Pi$ includes the magnetic pressure, $\bm f_v$ is the mechanical
forcing, and $\bm D_v$ and $\bm D_B$ denote viscous and resistive terms.
The ideal equations used in the scaling arguments are the inertial-range
form of equations~(\ref{eq:mhd_momentum_main}) and
(\ref{eq:mhd_induction_main}).  Writing
$\bm{\mathcal B}=\mathcal B\hat{\bm b}$ shows that both magnetic tension and
field-line stretching involve derivatives along the local magnetic field,
$\hat{\bm b}\!\cdot\!\bm\nabla$.  This is why Q2D motion must be defined in a
scale-dependent local magnetic frame.  The companion calculations also
include a modestly compressible sequence, but the condensate and its kinetic
excess persist there.  We therefore refer to incompressible MHD to better isolate the
mechanism studied in this paper.
%\end{revision}

\subsection{Periodic-box geometry}

\begin{figure}[b]
\centering
\includegraphics[width=\columnwidth]{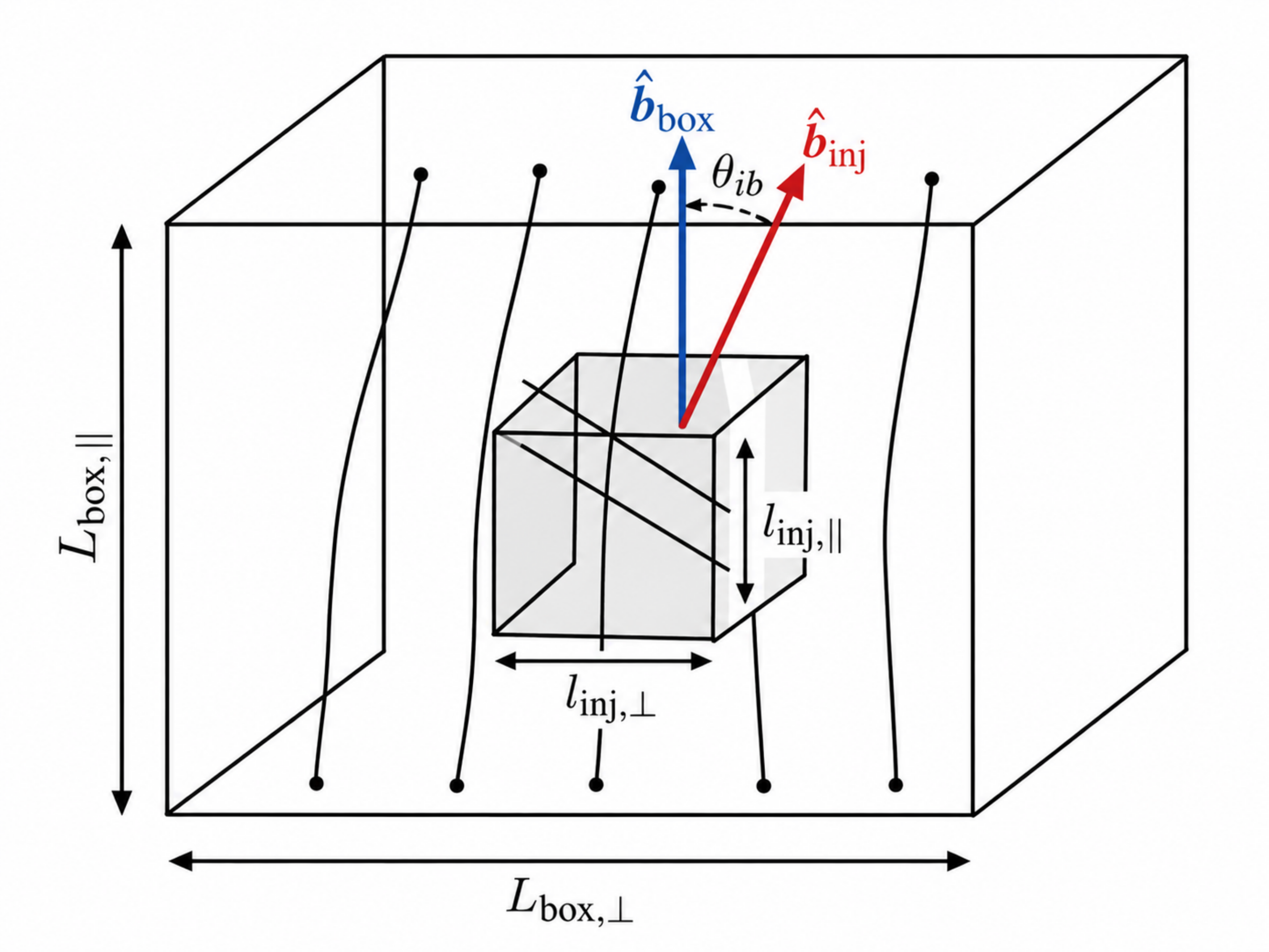}
\caption{Finite periodic-box geometry.  Isotropic driving acts at
$l_{\rm inj}$ inside a cubic domain of size $L_{\rm box}$.  Differential magnetic-field
wandering makes the injection-scale and box-scale coarse-grained
guide directions, $\hat{\bm b}_{\rm inj}$ and $\hat{\bm b}_{\rm box}$, differ
by the angle $\theta_{\rm ib}$.  The calculation and companion simulations
use this cubic geometry.  Extensions to non-cubic boxes and anisotropic
driving are collected in Appendix~\ref{app:alternative_forcing}.}
\label{fig:geometry}
\end{figure}

We consider a periodic cubic domain of size $L_{\rm box}$, with
$L_{\rm box,\parallel}=L_{\rm box,\perp}=L_{\rm box}$ and velocity driving
at a smaller, approximately isotropic scale $l_{\rm inj}$, as sketched in
Figure~\ref{fig:geometry}.  Directional subscripts are retained only where
the physical role of the box length matters.  Non-cubic domains and anisotropic driving are discussed in
Appendix~\ref{app:alternative_forcing}.  We define
\begin{equation}
M_A\equiv \frac{v_{3D}}{V_A}<1,
\qquad
V_A\equiv \frac{B_0}{\sqrt{4\pi\rho}},
\label{eq:MA3D_early_def}
\end{equation}
where $v_{3D}$ is the rms velocity of the ordinary three-dimensional
turbulent component, excluding the box-scale condensate, and $V_A$ is the
Alfv\'en speed based on the mean field $B_0$.  When the total rms velocity,
including the condensate, is intended we use $M_{A,{\rm tot}}$.

%\begin{revision}
Let $\bm B_{\rm inj}$ and $\bm B_{\rm box}$ be nested low-pass
coarse-grained magnetic fields evaluated at the same position and time, with
coarse-graining scales $l_{\rm inj}$ and $L_{\rm box}$,
\begin{equation}
\hat{\bm b}_{\rm inj}
=
\frac{\bm B_{\rm inj}}{|\bm B_{\rm inj}|},
\qquad
\hat{\bm b}_{\rm box}
=
\frac{\bm B_{\rm box}}{|\bm B_{\rm box}|}.
\end{equation}
Their instantaneous angular mismatch is
\begin{equation}
\theta_{\rm ib}(\bm x,t)
\equiv
\cos^{-1}\!\left[
\hat{\bm b}_{\rm inj}(\bm x,t)
\!\cdot\!
\hat{\bm b}_{\rm box}(\bm x,t)
\right].
\label{eq:thetaib_def}
\end{equation}
Before appreciable condensate backreaction, its rms dispersion is
\begin{equation}
\sigma_{\theta,0}^{2}
\equiv
\left\langle\theta_{\rm ib}^{2}\right\rangle_0
\simeq
\left\langle
\left|
\hat{\bm b}_{\rm inj}\!\times\!\hat{\bm b}_{\rm box}
\right|^2
\right\rangle_0,
\label{eq:sigma_theta_def}
\end{equation}
where $\langle\cdots\rangle_0$ denotes an average over spatial positions and
statistically stationary snapshots before the condensate shear appreciably changes
the magnetic geometry.  The second equality uses the small-angle
sub-Alfv\'enic ordering and the exact identity
$|\hat{\bm b}_{\rm inj}\!\times\!\hat{\bm b}_{\rm box}|^2
=\sin^2\theta_{\rm ib}$. 
%\end{revision}

Here and below, $\theta_{\rm ib}$ measures the change of magnetic-field
direction between the injection and box scales.  The local parallel direction
at $l_{\rm inj}$ is defined by the magnetic field coarse grained over scales
larger than $l_{\rm inj}$.  Magnetic variations on the injection scale itself
are fluctuations about this local field and are not included in
$\bm B_{\rm inj}$.  Thus equation~(\ref{eq:thetaib_def}) measures only the
change of the coarse-grained field direction between $l_{\rm inj}$ and
$L_{\rm box}$.  The scale used to define this injection-scale local field is
distinct from the parallel correlation length of its directional fluctuations.

The periodic box fixes $L_{\rm box}$ as the largest available scale and
retains inverse-transferred energy at that scale.  Open and unbounded systems
have a different large-scale energy balance.

\subsection{Scale-dependent local magnetic frame}

Throughout the paper, parallel and perpendicular directions are defined relative to the scale-dependent local magnetic field. At perpendicular scale $l_\perp$, we define $\hat{\bm b}_l$ by averaging the magnetic field over larger scales and measure $l_{\parallel,\rm loc}$ along this direction. This follows the local-field phenomenology established for Alfv\'enic turbulence \citep{LazarianVishniac1999,ChoVishniac2000,MaronGoldreich2001,ChoEtAl2002,ChoLazarian2003}.

A global $k_\parallel=0$ mode can vary along a tilted local field, while a mode with finite global $k_\parallel$ can vary only weakly along a local field segment. We therefore use global $k_\parallel=0$ as a numerical diagnostic and, for the companion Fourier forcing, as a directly forced source of long-coherence velocity; Q2D itself is defined by weak variation along the local magnetic field. Detailed rates and coherence conditions follow after the roadmap in Section~\ref{sec:physical_picture}.

\section{Weak MHD Turbulence as the Propagating Channel}
\label{sec:subalfvenic_background}

The finite-$k_\parallel$ part of sub-Alfv\'enic turbulence provides the ordinary propagating MHD channel that accompanies the condensate.  For an Alfv\'enic fluctuation with perpendicular scale $l_\perp$, parallel scale $l_\parallel$, and velocity amplitude $v_l$, the weak-interaction parameter is
\begin{equation}
\chi\sim \frac{v_l l_\parallel}{V_A l_\perp}\ll1 .
\end{equation}
A single collision therefore changes a wave packet only weakly, and many Alfv\'enic oscillations are required for an order-unity nonlinear change.  At the injection scale this gives the familiar weak-cascade estimate
\begin{equation}
\gamma_{\rm weak,inj}\sim \frac{v_{\rm inj,3D}^2}{V_A l_{\rm inj}},
\qquad
L_{\rm cas}\equiv\frac{V_A}{\gamma_{\rm weak,inj}}
\sim \frac{l_{\rm inj}}{M_A^2}.
\label{eq:Lcas_gate_intro}
\end{equation}

%\begin{revision}
For the isotropic injection and cubic domain studied here, the finite-box
comparison is
\begin{equation}
\frac{L_{\rm box}}{L_{\rm cas}}
\sim \frac{L_{\rm box}}{l_{\rm inj}}M_A^2.
\label{eq:cubic_box_processing_main}
\end{equation}
Substantial survival of the Q2D-capable supply is favored when this ratio is
small.  For the sake of simplicity and to correspond to simulations in the companion paper, the cubic box is used throughout the main calculations in the paper.
The extension to non-cubic boxes and anisotropic injection, which introduces
independent parallel and perpendicular lengths, is briefly discussed in
Appendix~\ref{app:alternative_forcing}.
%\end{revision}

A second length is needed to distinguish the appearance of oscillating modes from their cumulative cascade.  During one injection-scale turnover,
\begin{equation}
L_{\rm osc}\equiv V_A t_{{\rm nl},\rm inj}
\sim \frac{l_{\rm inj}}{M_A},
\label{eq:Losc_main}
\end{equation}
so $L_{\rm osc}<L_{\rm cas}$ for $M_A<1$.  If $L_{\rm box}<L_{\rm osc}$, the relevant condensate feed is predominantly nonpropagating/local-Q2D.  If
$L_{\rm osc}<L_{\rm box}<L_{\rm cas}$, finite-$k_\parallel$ Alfv\'enic modes fit and oscillate in the box, but their weak cascade is still too slow to process them efficiently; the finite-time phase calculation in Appendix~\ref{app:q2d_survival} shows that the subset with order-unity phase change over a Q2D turnover can still supplement the condensate feed.  Only when $L_{\rm cas}\lesssim L_{\rm box}$ does ordinary forward MHD processing become efficient within the domain.  Thus $L_{\rm osc}\sim L_{\rm box}$ marks the onset of an oscillating feeder population, whereas $L_{\rm cas}\sim L_{\rm box}$ remains the upper-$M_A$ survival crossover.

\section{Physical Roadmap: Two Transfer Channels in a Finite Periodic Box}
\label{sec:physical_picture}

The condensate is most simply understood by starting from the discrete parallel spectrum of the periodic box.  Along the mean magnetic field,
\begin{equation}
k_{\parallel,n}=\frac{2\pi n}{L_{\rm box}},
\qquad
\omega_n=\pm V_A k_{\parallel,n}.
\end{equation}
The $n=0$ component is nonpropagating, whereas the first propagating Alfv\'enic harmonic has $|\omega_1|\sim V_A/L_{\rm box}$, apart from the Fourier convention.  Thus the linear box spectrum contains a genuine gap between zero frequency and the first propagating Alfv\'enic mode.

At small $M_A$, the difference between the global guide-field direction and the local magnetic-field direction is a small rotation.  Such a coherent tilt perturbs the representation of the discrete harmonics but does not manufacture a continuum of propagating modes inside this gap.  The local frame nevertheless remains essential dynamically: Q2D motion means weak \emph{genuine} variation along the local magnetic field, not merely membership in the global $k_\parallel=0$ plane.

Velocity driving can therefore populate a long-coherence/Q2D response together with propagating finite-local-$k_\parallel$ Alfv\'enic fluctuations.  The exact global $k_\parallel=0$ layer is the cleanest nonpropagating Fourier subset of the first population, but the two definitions are not identical.  The condensate is fed directly by the Q2D population and, in the intermediate finite-box regime identified below, can also receive a finite contribution from slowly phase-mismatched oscillating Alfv\'enic modes.  The remaining propagating population supplies the accompanying three-dimensional MHD turbulence.

\paragraph{\textit{The Q2D feed and the exact zero harmonic.}}
Fourier forcing acts throughout the box and directly supplies velocity at the forced wavevectors.  Power supplied to the nonpropagating sector therefore does not have to propagate from a boundary or be generated by a cascade from finite $k_\parallel$.  The companion forcing experiment in which the exact global $k_\parallel=0$ layer is removed directly tests the importance of that global-zero subset for the adopted forcing mask; it does not by itself measure the full local-Q2D source.

Because global $k_\parallel=0$ and local Q2D are not identical, the relevant
induction is set by the genuine parallel derivative that remains after
following the local field.  A velocity fluctuation with negligible residual
parallel variation is therefore not compelled to become strong MHD turbulence
within one perpendicular turnover; Appendix~\ref{app:q2d_feed_supply} gives
the induction calculation.

\begin{figure*}[t]
\centering
\includegraphics[width=0.96\textwidth]{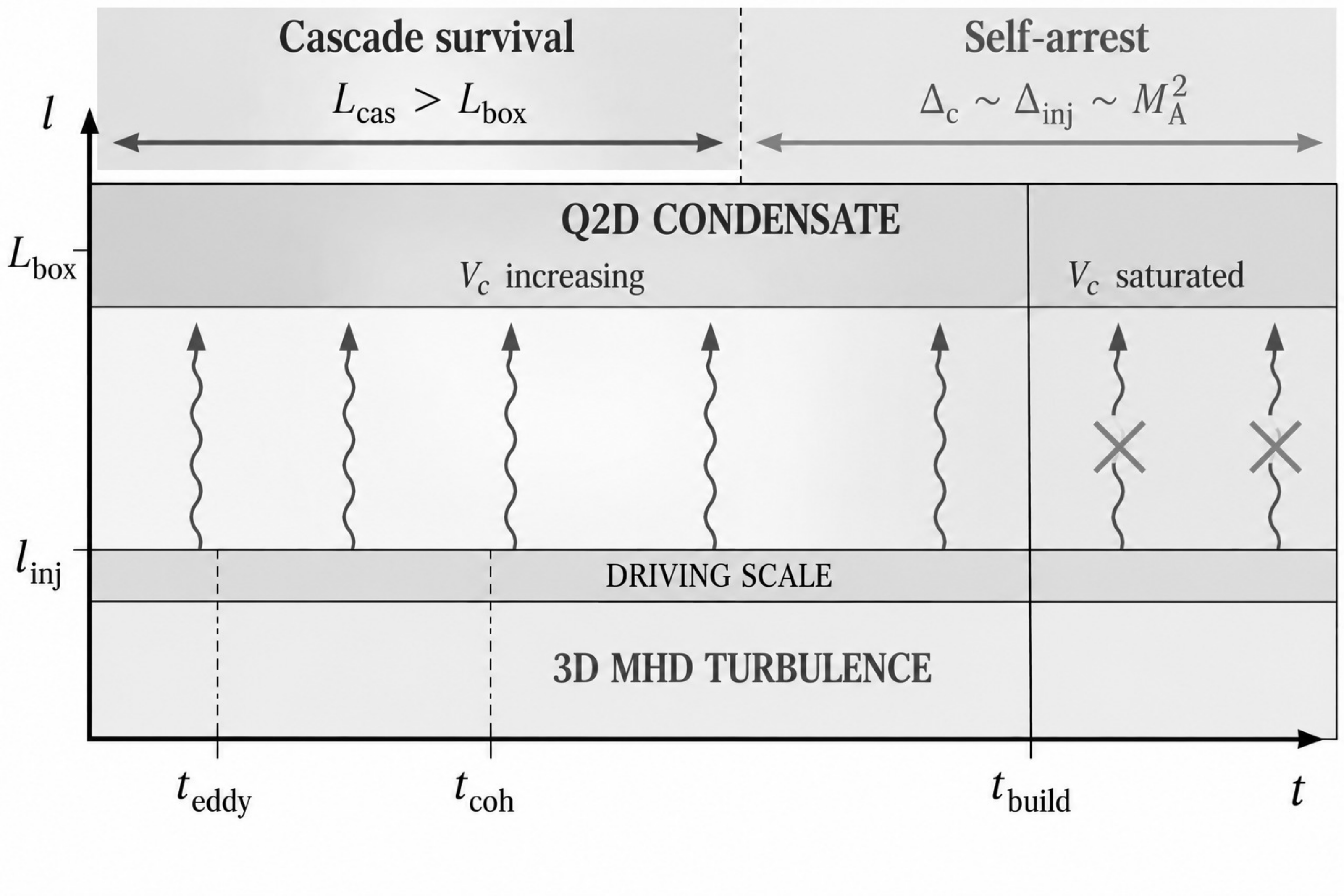}
\caption{Schematic evolution of the velocity condensate.  When $L_{\rm cas}>L_{\rm box}$, Q2D motions survive forward MHD processing and feed the condensate, so $V_c$ grows.  Before appreciable condensate shear, stationary sub-Alfv\'enic turbulence maintains a natural distribution of injection-to-box magnetic-field angles with rms width $\sigma_{\theta,0}\sim M_A^2$.  As $V_c$ grows, its shear displaces this pre-existing angular distribution.  Near $t_{\rm build}$ the displacement becomes comparable to $\sigma_{\theta,0}$, cross-scale communication is strongly suppressed, and $V_c$ saturates.  The wavy arrows show Q2D feeding from the driving scale, and the crosses mark its suppression after self-arrest.}
\label{fig:survival_self_arrest}
\end{figure*}

\paragraph{\textit{Survival against the forward MHD cascade.}}
Direct Q2D supply does not by itself guarantee condensation, but the appearance of propagating modes is not identical to the onset of an efficient forward cascade.  The two relevant lengths are
$L_{\rm osc}\sim l_{\rm inj}/M_A$ and
$L_{\rm cas}\sim l_{\rm inj}/M_A^2$.  This gives three regimes:
\begin{equation}
\begin{array}{ll}
L_{\rm box}<L_{\rm osc}: &
\hbox{predominantly nonpropagating/Q2D feed},\\
L_{\rm osc}<L_{\rm box}<L_{\rm cas}: &
\hbox{Q2D plus oscillating Alfv\'enic feed},\\
L_{\rm cas}\lesssim L_{\rm box}: &
\hbox{efficient forward MHD processing}.
\end{array}
\label{eq:three_feeding_regimes}
\end{equation}
In the middle regime the lowest finite-$k_\parallel$ harmonics can remain sufficiently phase coherent to supplement the Q2D feed even though they are genuine Alfv\'en waves; rapidly oscillating modes phase-average away.  Appendix~\ref{app:q2d_survival} gives the finite-time phase calculation.  The spectrum remains discrete throughout: $L_{\rm osc}\sim L_{\rm box}$ marks the appearance of oscillating feeders, whereas $L_{\rm cas}\sim L_{\rm box}$ marks efficient forward MHD processing.  Figure~\ref{fig:survival_self_arrest} separates this survival condition from the later self-arrest of the Q2D feed.

\paragraph{\textit{Inverse kinetic transfer.}}
The locally Q2D velocity interacts nonlinearly in the perpendicular plane.  While magnetic fluctuations and nonlinear magnetic terms need not vanish, its predominantly kinetic dynamics can approach the hydrodynamic two-dimensional limit and transfer kinetic energy toward larger perpendicular scales.  We denote by $f_{\rm Q2D}$ the forcing-dependent fraction of injected kinetic power that enters this response,
\begin{equation}
\varepsilon_{\rm Q2D}\sim f_{\rm Q2D}\varepsilon_{\rm drive}.
\end{equation}
In the intermediate regime, a phase-coherent part of the oscillating
population can contribute additional power $\varepsilon_{\rm osc}$ to the
same inverse dynamics.  We therefore define
\begin{equation}
\varepsilon_{\rm feed}\equiv
\varepsilon_{\rm Q2D}+\varepsilon_{\rm osc},
\label{eq:eps_feed_total}
\end{equation}
where $\varepsilon_{\rm osc}$ vanishes parametrically when the propagating
modes are strongly phase averaged.  The power that survives subsequent
forward-MHD processing is
$\varepsilon_{\rm inv,eff}\sim f_{\rm surv}\varepsilon_{\rm feed}$.
Neither the feeder partition nor $f_{\rm surv}$ is assumed universal.

\paragraph{\textit{Periodic retention and the propagating channel.}}
The inverse transfer continues toward larger $l_\perp$ until it reaches the largest available perpendicular scale.  Periodicity does not cause this inverse transfer; it prevents the transferred energy from escaping to indefinitely larger scales.  Continued forcing can therefore accumulate kinetic energy at $l_\perp\sim L_{\rm box}$ and form a velocity condensate.

The finite-$k_\parallel$ response propagates Alfv\'enically and ultimately
participates in the weak forward MHD cascade described in
Section~\ref{sec:subalfvenic_background}.  In the intermediate regime its
lowest, slowly phase-mismatched harmonics can also contribute to
$\varepsilon_{\rm feed}$ before cumulative forward cascading becomes
effective.  Thus the inverse and forward channels coexist and can share part
of the propagating population without requiring the nonpropagating Q2D feed
to pass first through the forward cascade.

\paragraph{\textit{Growth changes the natural cross-scale geometry.}}
Periodic retention alone would allow the condensate to grow continually.  Saturation instead follows from feedback on the magnetic geometry through which newly supplied motions communicate with the box scale.  Before an appreciable condensate is present, statistically stationary sub-Alfv\'enic turbulence has already established a natural distribution of relative directions between the magnetic fields coarse-grained at $l_{\rm inj}$ and $L_{\rm box}$.  After the common $O(M_A)$ rotation is removed, the rms width of this distribution is
\begin{equation}
\sigma_{\theta,0}
\sim
M_A^2
\left(1-\frac{l_{\rm inj}}{L_{\rm box}}\right)^{1/2}.
\label{eq:roadmap_theta_ib}
\end{equation}
This finite dispersion is part of the self-sustained magnetic geometry within which the injection- and box-scale Q2D populations communicate and exchange energy.

A box-scale condensate that is Q2D with respect to the box-scale local field has a finite projected shear along an injection-scale local field.  Using a typical angle from the natural distribution,
\begin{equation}
(\hat{\bm b}_{\rm inj}\!\cdot\!\bm\nabla)\bm V_c
\sim
\sigma_{\theta,0}\frac{V_c}{L_{\rm box}}.
\label{eq:roadmap_projected_shear}
\end{equation}
Over a box-scale Alfv\'enic communication time $\tau_{\rm coh}\sim L_{\rm box}/V_A$, the condensate therefore changes the injection-to-box angular correspondence by an amount of order
\begin{equation}
\delta\theta_c
\sim
\sigma_{\theta,0}\frac{V_c}{V_A}.
\label{eq:roadmap_delta_sh}
\end{equation}
The cancellation of $L_{\rm box}$ has the same simple origin as before: a larger box weakens the shear but lengthens the communication time by the same factor.

For a transparent estimate of how this affects the feed, we approximate the unperturbed distribution of the relevant signed angular displacement by a Gaussian of rms width $\sigma_{\theta,0}$.  A displacement $\delta\theta_c$ then reduces the population that remains within the natural cross-scale correspondence approximately as
\begin{equation}
\frac{\varepsilon_{\rm feed}(V_c)}{\varepsilon_{\rm feed}(0)}
\simeq
\exp\!\left[-\frac{1}{2}
\left(\frac{\delta\theta_c}{\sigma_{\theta,0}}\right)^2\right].
\label{eq:roadmap_gaussian_feed}
\end{equation}
The Gaussian provides a transparent closure for the crossover.  An exponential or the measured distribution would change its detailed shape while preserving the physical criterion: feeding remains possible while the condensate-induced change lies within the natural dispersion and becomes strongly suppressed once it exceeds that dispersion.

\paragraph{\textit{Self-arrest and turbulent reconnection.}}
The crossover to self-arrest therefore occurs at scaling accuracy when
\begin{equation}
\delta\theta_c\sim\sigma_{\theta,0},
\end{equation}
which with equation~(\ref{eq:roadmap_delta_sh}) gives
\begin{equation}
\frac{V_{c,\rm sh}}{V_A}\sim O(1).
\label{eq:roadmap_Vc_arrest}
\end{equation}
The weak dependence on $M_A$ now has a direct physical meaning: the same turbulent magnetic ecosystem sets both the natural inter-scale angular dispersion and the scale against which the condensate-induced change must be judged.  No second independent $M_A^2$ ``gate width'' is required.  The criterion ceases to be meaningful as $l_{\rm inj}\rightarrow L_{\rm box}$, where the two coarse-graining scales are no longer distinct.

Turbulent reconnection is a natural part of this feedback rather than an additional phenomenological sink.  Once condensate shear pushes newly supplied structures outside the angular range naturally connecting the injection and box scales, the eddies can remain locally long-coherent while no longer participating efficiently in the special box-scale Q2D sector.  LV99-type turbulent reconnection renews their magnetic connectivity and thereby provides a route for the newly supplied kinetic energy to acquire finite local $\varkappa_\parallel$, induction, and magnetic tension and to enter the ordinary propagating three-dimensional cascade.  The condensate therefore arrests its own continuing feed by changing the magnetic geometry that normally communicates between scales; reconnection need not dissipate the kinetic condensate that has already accumulated.

The resulting state naturally contains a predominantly kinetic condensate together with an approximately Alfv\'enic three-dimensional component.  The total kinetic energy can therefore substantially exceed the magnetic fluctuation energy without requiring the underlying three-dimensional MHD cascade itself to possess the same imbalance.  The following sections quantify the feeder supply, its survival against finite-box MHD processing, the inverse transfer, and this geometrical self-arrest.  The roles are distinct: forcing and local geometry determine the supplied spectrum; $L_{\rm osc}/L_{\rm box}$ determines when an oscillating contribution can avoid strong phase averaging; $L_{\rm cas}/L_{\rm box}$ determines when forward processing becomes efficient; and the differential local-field geometry, condensate shear, and turbulent reconnection determine when continued Q2D feeding is arrested.

\section{Quantitative Theory: Feeder Supply and Inverse Transfer}
\label{sec:velocity_driving}

\subsection{Direct Q2D supply in the companion forcing}

The forcing used in the companion simulations is a finite Fourier mask rather than a localized physical source.  It acts throughout the periodic volume and can therefore inject velocity directly into the global $k_\parallel=0$ layer as well as into finite-$k_\parallel$ modes.  Let
\begin{equation}
\varepsilon_{\rm Q2D}=f_{\rm Q2D}\varepsilon_{\rm drive}
\label{eq:eps2d}
\end{equation}
denote the power that actually enters the locally Q2D kinetic response.  The coefficient $f_{\rm Q2D}$ is measurable and depends on the forcing mask and the local magnetic geometry; no universal value is assumed.

Equation~(\ref{eq:eps2d}) describes the nonpropagating/Q2D part of the
feed.  In the intermediate regime the phase-coherent oscillating contribution
adds to it, so the source relevant to condensation is
$\varepsilon_{\rm feed}=\varepsilon_{\rm Q2D}+\varepsilon_{\rm osc}$.
The companion Fourier forcing is useful because both contributions can in
principle be diagnosed mode by mode.

The exact global zero mode is a particularly clean nonpropagating source, but the physical Q2D component must be diagnosed in the scale-dependent local magnetic frame.  A common $O(M_A)$ tilt of that frame is only a rotation and does not change the cascade physics.  What matters is the differential field-direction variation that cannot be transformed away.  At small $M_A$ this first genuine distortion is of order $M_A^2$, setting the natural rms dispersion $\sigma_{\theta,0}\sim M_A^2$ of the inter-scale magnetic geometry.  This should not be confused with the condition for complete magnetization in one perpendicular turnover.  If $\mu\equiv k_{\parallel,\rm loc}/k_\perp$, induction gives $b_{\rm ind}/v\sim\mu/M_A$, so $b_{\rm ind}\sim v$ in one turnover only at the larger scale $\mu\sim M_A$.  For a differential distortion $\mu\sim M_A^2$, the first-turnover magnetic response is only $b_{\rm ind}/v\sim M_A\ll1$: the feeder remains predominantly kinetic.  The $M_A^2$ scale is therefore a local geometrical differential-distortion scale, not the parallel wavenumber of a continuously available Alfv\'en eigenmode.

\subsection{Why the Q2D velocity is not born as strong MHD turbulence}

The existence of perpendicular velocity shear alone does not require an order-unity magnetic response within one turnover.  The leading guide-field induction of a transverse velocity is proportional to its derivative along the local field.  For an exactly local-Q2D motion this source vanishes; for a nearly Q2D motion it is correspondingly small.  Thus the directly forced Q2D response can remain predominantly kinetic instead of immediately joining an ordinary strong MHD cascade.

The detailed nonlinear-induction terms, including the conditions under which finite local parallel structure regenerates a magnetic response, are audited in Appendix~\ref{app:q2d_feed_supply}.

\subsection{Finite-box survival and the upper-$M_A$ crossover}
\label{subsec:finite_box_survival}

Supply and survival against ordinary MHD processing are separate questions.
The forcing and local geometry determine the nonpropagating Q2D power and the
spectrum of finite-$k_\parallel$ motions.  The lower crossover
$L_{\rm osc}\sim L_{\rm box}$ determines when the lowest propagating
harmonics cease to be strongly phase averaged over a Q2D turnover; the upper
crossover $L_{\rm cas}\sim L_{\rm box}$ determines when
finite-parallel-structure motions can undergo an order-unity forward MHD
cascade within the available parallel extent of the box.

For the scaling estimate we assume that the relevant competing population is weak and sub-Alfv\'enic at the injection scale, with perpendicular scale $l_{\rm inj}$, three-dimensional/propagating velocity amplitude $v_{\rm inj,3D}=M_A V_A$, and parallel coherence length of order the injection scale.  The standard weak-interaction estimate then gives
\begin{equation}
\gamma_{\rm cas}\sim \frac{v_{\rm inj,3D}^2}{V_A l_{\rm inj}},
\qquad
L_{\rm cas}\equiv\frac{V_A}{\gamma_{\rm cas}}
\sim \frac{l_{\rm inj}}{M_A^2}.
\label{eq:Lcas_survival}
\end{equation}
Here $L_{\rm cas}$ is the parallel distance over which repeated weak
interactions produce an order-unity nonlinear change.  It is not a wavelength
and does not imply the existence of propagating modes below the first allowed
box harmonic.  The shorter communication length
\begin{equation}
L_{\rm osc}\sim\frac{l_{\rm inj}}{M_A}
\label{eq:Losc_quant}
\end{equation}
sets the distinct lower crossover.  For
$L_{\rm osc}<L_{\rm box}<L_{\rm cas}$, oscillating modes can contribute to
$\varepsilon_{\rm feed}$ without yet being efficiently processed by the
forward cascade.

The physical comparison is therefore between this nonlinear processing length and the finite parallel box size.  When
\begin{equation}
L_{\rm cas}\gg L_{\rm box},
\label{eq:survival_condition}
\end{equation}
the allowed propagating fluctuations experience only a small cumulative nonlinear change over the box.  Forward MHD processing is then too slow to remove an order-unity fraction of the Q2D-capable supply, so substantial power can remain available to the inverse kinetic-transfer channel.

As $M_A$ increases, $L_{\rm cas}$ decreases.  The survival of the Q2D feed is expected to deteriorate when
\begin{equation}
L_{\rm cas}\sim L_{\rm box},
\end{equation}
and for
\begin{equation}
L_{\rm cas}\lesssim L_{\rm box}
\end{equation}
ordinary MHD processing can become effective within the domain and substantially reduce the power available to the condensate.  Substituting equation~(\ref{eq:Lcas_survival}) gives the scaling location of this crossover,
\begin{equation}
M_{A,c}\sim
\left(\frac{l_{\rm inj}}{L_{\rm box}}\right)^{1/2}.
\label{eq:MAc_survival}
\end{equation}

Equation~(\ref{eq:MAc_survival}) locates the finite-box crossover parametrically.  Its width and numerical position depend on the forcing mask, the distribution of parallel wavenumbers, local-field geometry, and order-unity details of the weak interaction.  The controlling ratio is $L_{\rm box}/L_{\rm cas}\sim(L_{\rm box}/l_{\rm inj})M_A^2$, with condensation favored when this ratio is small and progressively suppressed as it becomes order unity or larger.

For bookkeeping we write the power that survives into the inverse channel as
\begin{equation}
\varepsilon_{\rm inv,eff}\sim
f_{\rm surv}\,\varepsilon_{\rm feed}
=
f_{\rm surv}
\left(\varepsilon_{\rm Q2D}+\varepsilon_{\rm osc}\right),
\label{eq:eps_inv_survival}
\end{equation}
where $\varepsilon_{\rm osc}$ includes only the part of the oscillating
population that remains sufficiently phase coherent to participate in the
inverse dynamics.  The phase calculation determines when this contribution
is not parametrically suppressed, but not its numerical efficiency.
$f_{\rm surv}$ remains of order unity while
$L_{\rm cas}\gg L_{\rm box}$ and decreases through the upper crossover.

\subsection{Inverse transport and finite-box accumulation}

Once a finite Q2D kinetic population is supplied, its perpendicular nonlinear rate is
\begin{equation}
\gamma_{\rm Q2D}\sim \frac{v_l}{l_\perp}.
\end{equation}
The corresponding hydrodynamic-like dynamics transfers kinetic energy toward larger $l_\perp$.  At scaling accuracy we take the inverse-transfer efficiency of the surviving predominantly kinetic Q2D population to be order unity; any nonuniversal efficiency can be measured directly from spectral fluxes or absorbed into $f_{\rm Q2D}$.

In a periodic domain the inverse transfer terminates at the largest available perpendicular scale.  Before backreaction becomes important, the condensate energy therefore grows approximately as
\begin{equation}
\frac{dV_c^2}{dt}\sim 2\varepsilon_{\rm inv,eff}-2\varepsilon_{\rm loss,c},
\label{eq:cond_energy}
\end{equation}
where $\varepsilon_{\rm loss,c}$ denotes genuine losses of energy already stored in the condensate.  The distinction is important: redistribution of newly injected power into the propagating MHD channel reduces $\varepsilon_{\rm inv,eff}$, whereas viscosity or other damping of the existing box-scale flow contributes to $\varepsilon_{\rm loss,c}$.

The propagating finite-$k_\parallel$ population evolves simultaneously
through the weak forward cascade.  At the smallest $M_A$ the feed is dominated
by the nonpropagating/Q2D population.  Once
$L_{\rm osc}<L_{\rm box}$, the lowest propagating harmonics can supplement
that feed while $L_{\rm cas}>L_{\rm box}$ still keeps cumulative forward
processing weak.  Increasing $M_A$ further shortens $L_{\rm cas}$ until
forward MHD processing becomes effective within the box, providing the
physical upper-$M_A$ cutoff of the condensating regime.

\section{Condensate Backreaction and Geometrical Self-Arrest}
\label{sec:condensate_backreaction}

The inverse transfer and periodic retention explain how the condensate grows, but not why it stops.  The key point is that the unsheared turbulence is not organized around perfectly coincident magnetic directions at $l_{\rm inj}$ and $L_{\rm box}$.  It maintains a stationary distribution of their relative directions.  That distribution is part of the turbulent state that permits dynamical communication and energy exchange between scales, including the long-coherence Q2D populations relevant here.  The condensate acts on this pre-existing geometry: its shear changes the injection-to-box angular correspondence rather than creating a mismatch from an initially aligned state.

\subsection{Natural angular dispersion}
\label{subsec:angular_mismatch}

Let $\theta_{\rm ib}$ denote the instantaneous relative angle between the magnetic fields coarse-grained at the injection and box scales.  In the statistically stationary state before appreciable condensate backreaction, denote its rms dispersion by $\sigma_{\theta,0}$.  A coherent $O(M_A)$ tilt rotates both local frames together and therefore does not contribute.  The first non-common directional variation is $O(M_A^2)$.  Dividing the box, for a simple estimate, into $N\simeq L_{\rm box}/l_{\rm inj}$ independent directional elements gives
\begin{equation}
\sigma_{\theta,0}
\sim
M_A^2
\left(1-\frac{l_{\rm inj}}{L_{\rm box}}\right)^{1/2}.
\label{eq:theta_box}
\end{equation}
The square-root factor provides a finite-separation estimate.  Correlations between neighboring elements modify its detailed form, while $\sigma_{\theta,0}$ remains directly measurable in the turbulence before the condensate substantially modifies the cross-scale geometry.

The finite width in equation~(\ref{eq:theta_box}) characterizes the natural magnetic environment in which the injection and box scales remain dynamically connected.  Q2D structures at $l_{\rm inj}$ can feed box-scale Q2D structures across the distribution represented by $\sigma_{\theta,0}$ rather than requiring identical local magnetic directions.

\subsection{How condensate shear changes the distribution}
\label{subsec:condensate_backreaction}

A condensate satisfying $(\hat{\bm b}_{\rm box}\!\cdot\!\bm\nabla)\bm V_c\simeq0$ has a projected shear along a typical injection-scale local field,
\begin{equation}
(\hat{\bm b}_{\rm inj}\!\cdot\!\bm\nabla)\bm V_c
\sim
\sigma_{\theta,0}\frac{V_c}{L_{\rm box}}.
\label{eq:theta_shear_projection}
\end{equation}
Over $\tau_{\rm coh}\sim L_{\rm box}/V_A$, this produces an angular displacement of the natural cross-scale correspondence of order
\begin{equation}
\delta\theta_c
\sim
\sigma_{\theta,0}\frac{V_c}{V_A}.
\label{eq:shear_angular_displacement}
\end{equation}
Thus the relevant feedback is a change of the existing distribution of $\theta_{\rm ib}$, not the appearance of a second independent geometrical tolerance.

We represent the gradual loss of feeding with a Gaussian model for the relevant signed angular displacement in the unperturbed turbulence,
\begin{equation}
P_0(\theta)
=\frac{1}{\sqrt{2\pi}\sigma_{\theta,0}}
\exp\!\left(-\frac{\theta^2}{2\sigma_{\theta,0}^2}\right).
\label{eq:theta_gaussian}
\end{equation}
If condensate shear shifts this distribution by $\delta\theta_c$, the surviving cross-scale feed is correspondingly approximated by
\begin{equation}
\varepsilon_{\rm inv}(V_c)
\simeq
\varepsilon_{\rm inv}(0)
\exp\!\left[-\frac{1}{2}
\left(\frac{\delta\theta_c}{\sigma_{\theta,0}}\right)^2\right].
\label{eq:gaussian_feed_suppression}
\end{equation}
The Gaussian supplies a simple interpolation across the crossover.  Exponential or measured non-Gaussian statistics change the detailed decline of the feed while preserving the central prediction that the controlling variable is the condensate-induced angular change measured relative to the natural dispersion of the unsheared turbulent state.

\begin{figure*}[t]
\centering
\includegraphics[width=0.98\textwidth]{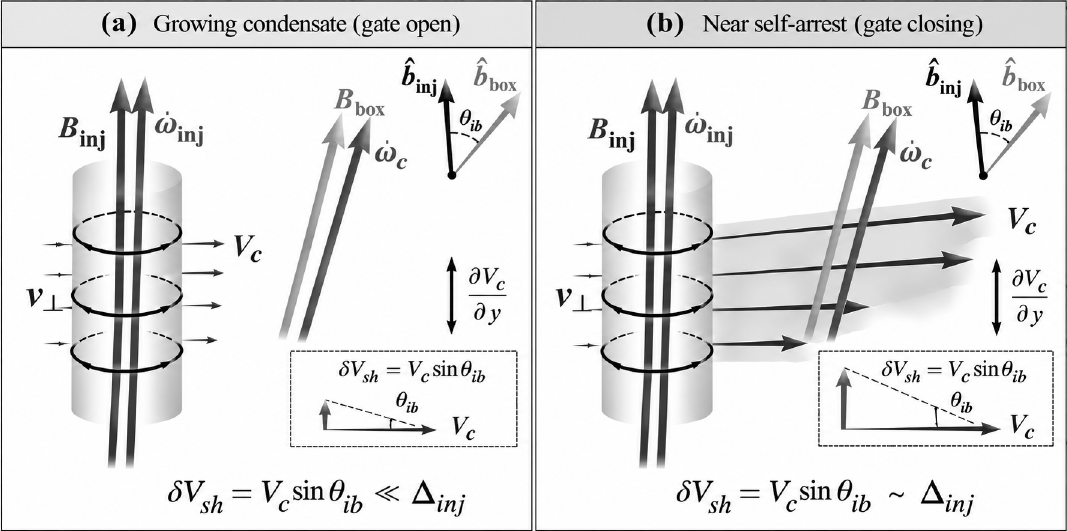}
\caption{Cross-scale self-arrest as a deformation of the natural turbulent magnetic geometry.  (a) Before appreciable condensate shear, the injection-to-box field angle has a self-sustained distribution of rms width $\sigma_{\theta,0}\sim M_A^2$; Q2D structures within this natural dispersion remain dynamically connected and feed the box-scale condensate.  (b) Growing condensate shear changes the inter-scale angle by $\delta\theta_c$.  Feeding is progressively reduced as $\delta\theta_c$ approaches $\sigma_{\theta,0}$ and is strongly suppressed once the displacement lies outside the naturally sampled angular range.  The incoming structures can remain locally Q2D; what is lost is their efficient cross-scale correspondence.}
\label{fig:self_arrest_physical}
\end{figure*}

\subsection{Geometrical self-arrest condition}
\label{subsec:saturation_condition}

Equation~(\ref{eq:gaussian_feed_suppression}) makes self-arrest a crossover rather than an artificial sharp gate.  At scaling accuracy the feed becomes strongly reduced when
\begin{equation}
\delta\theta_c\sim\sigma_{\theta,0}.
\label{eq:saturation_general}
\end{equation}
Using equation~(\ref{eq:shear_angular_displacement}) gives
\begin{equation}
\frac{V_{c,\rm sh}}{V_A}\sim O(1).
\label{eq:Vc_general}
\end{equation}
The near cancellation of the $M_A$ dependence is therefore not a coincidence between two separately introduced $M_A^2$ quantities.  The natural dispersion and the displacement that disrupts communication refer to the same cross-scale magnetic geometry.  The condensate becomes dynamically important when it changes that geometry by an amount comparable to the variation already sustained by the turbulence itself.

%\begin{revision}
Equation~(\ref{eq:Vc_general}) is obtained for finite sub-Alfv\'enic
turbulence with isotropic driving.  The same finite-$M_A$ geometrical factor
enters the natural angular dispersion and the shear-induced displacement and
cancels in their ratio.\footnote{
The generalization for non-cubic box is given in
Appendix~\ref{app:alternative_forcing}.}
%\end{revision}

The criterion is meaningful only when $l_{\rm inj}$ and $L_{\rm box}$ are distinct scales.  As $l_{\rm inj}\rightarrow L_{\rm box}$, $\sigma_{\theta,0}\rightarrow0$ and this two-scale self-arrest construction loses its applicability rather than predicting a singular condensate amplitude.

The arrest does not require an additional dissipative sink.  Once the condensate-induced displacement exceeds the naturally sampled angular range, the incoming eddies may still satisfy $\varkappa_{\parallel,\rm inj}\sim0$ in their own local frame, but they no longer communicate efficiently with the coarse-grained $\varkappa_{\parallel,\rm box}\sim0$ sector.  LV99 turbulent reconnection provides the natural means for these now-mismatched structures to change connectivity.  The renewed connections expose the injected velocity to finite local parallel gradients, induction, and magnetic tension, transferring newly supplied energy into finite-$\varkappa_\parallel$, propagating MHD motions and the ordinary three-dimensional cascade.  Reconnection therefore completes the redirection associated with self-arrest; it does not remove the kinetic energy already stored in the condensate.

\subsection{Joint action of self-arrest and viscous loss}
\label{subsec:combined_budget}

Before self-arrest, the condensate grows from the inverse kinetic power that survives finite-box MHD processing, while viscosity removes energy already stored at the box scale.  With $\varepsilon_{\rm inv,eff}\sim f_{\rm surv}\varepsilon_{\rm feed}$, at scaling level
\begin{equation}
\frac{dV_c^2}{dt}
\sim
2\varepsilon_{\rm inv}
-2\gamma_{\nu,c}V_c^2 .
\label{eq:combined_condensate_budget}
\end{equation}
The two saturation mechanisms are physically distinct.  Geometrical self-arrest reduces the continuing inverse feed by redirecting newly supplied motions into three-dimensional MHD dynamics, whereas viscous saturation dissipates the condensate that has already accumulated.

The observable amplitude is therefore set by the smaller of the geometrical and viscous limits,
\begin{equation}
V_{c,\rm sat}\sim
\min\!\left(V_{c,\rm sh},V_{c,\nu}\right),
\label{eq:combined_limited_amplitude}
\end{equation}
with
\begin{equation}
V_{c,\rm sh}\sim
V_A
\label{eq:shear_reach_condition}
\end{equation}
from equation~(\ref{eq:Vc_general}).  The viscous limit is given in Appendix~\ref{app:inverse_viscous_cutoff}.  Here finite-box survival controls how much power reaches the inverse branch, whereas geometrical self-arrest controls how the growing condensate shuts off continued feeding.  These are distinct stages of the physics.

\subsection{Energy ratio}
\label{subsec:energy_ratio}

Once the condensate amplitude is known, its most visible consequence is the apparent kinetic--magnetic imbalance.

The kinetic excess has a simple physical origin.  The ordinary
three-dimensional component remains approximately Alfv\'enic, whereas the
condensate adds predominantly kinetic energy.  Thus, at scaling level,
\begin{equation}
E_B\simeq E_{B,3D},\qquad
E_k\simeq E_{k,3D}+E_c ,
\label{eq:energy_components_condensate}
\end{equation}
with $E_{B,3D}\sim E_{k,3D}\propto M_A^2V_A^2$ and
$E_c\sim V_c^2$.  The magnetic-to-kinetic ratio therefore decreases as the
condensate becomes dominant.

In the condensate-dominated regime this immediately gives
\begin{equation}
\frac{E_B}{E_k}
\sim
M_A^2\left(\frac{V_A}{V_c}\right)^2 .
\label{eq:energy_ratio_condensate_limit}
\end{equation}
Because geometrical self-arrest occurs when the condensate changes the inter-scale angle by an amount comparable to its natural dispersion, $V_c/V_A$ is expected to vary only weakly with $M_A$ over the condensating range and the resulting conditional prediction is
\begin{equation}
\frac{E_B}{E_k}\propto M_A^2 .
\label{eq:energy_ratio_quadratic_main}
\end{equation}
this conditional quadratic behavior does not require the
three-dimensional MHD component to depart from its ordinary Alfv\'enic
energy relation.  It results from adding a predominantly kinetic Q2D
condensate to an otherwise approximately Alfv\'enic turbulent background.
The interpolation away from the condensate-dominated limit and the
finite-component bookkeeping are given in
Appendix~\ref{app:energy_ratio_detail}.

\section{Numerical Tests of the Physical Picture}
\label{sec:comparison_theory_numerics}

\subsection{A public-data Fourier-space check}

A public simulation shows that the proposed separation is observable in
Fourier space.  The kinetic excess is strongly
concentrated in box-scale velocity power with global $k_\parallel=0$, whereas
the magnetic fluctuation has much less power in that sector.  This is
consistent with the condensate interpretation.  A global Fourier cut and a
local-field Q2D decomposition identify different populations, so this check
addresses the global Fourier-space signature.

The local-field test uses the Q2D decomposition developed in this paper.  The
public-data selection, normalization, component reconstruction, and numerical values are given in
Appendix~\ref{app:public_data_example}.

\subsection{Comparison with the companion simulations}
\label{sec:comparison_companion}

\citet{ChoLazarian2026} provide the most direct numerical comparison with the present theory through controlled forcing-scale sequences, time histories, Fourier-sector decompositions, separate kinetic and magnetic energies, a compressible sequence, and the REF1 forcing control.  Table~\ref{tab:companion_theory_comparison} separates direct diagnostics from quantities inferred from the existing diagnostics.  In particular, the simulations directly resolve the global $k_\parallel=0$ sector, whereas the theory is formulated in terms of a local-field Q2D sector.

\begin{table*}
\centering
\caption{Theory--simulation comparison with the companion paper \citep{ChoLazarian2026}.}
\label{tab:companion_theory_comparison}
\small
\setlength{\tabcolsep}{3pt}
\renewcommand{\arraystretch}{1.08}
\begin{tabular}{llll}
\hline
\parbox[t]{0.16\textwidth}{\raggedright \textbf{Test}\strut} &
\parbox[t]{0.24\textwidth}{\raggedright \textbf{Theory}\strut} &
\parbox[t]{0.34\textwidth}{\raggedright \textbf{Numerics}\strut} &
\parbox[t]{0.16\textwidth}{\raggedright \textbf{Status}\strut} \\\hline
\parbox[t]{0.16\textwidth}{\raggedright Q2D sector\strut} &
\parbox[t]{0.24\textwidth}{\raggedright Kinetic excess in Q2D velocity; local-field 3D component approximately Alfv'enic.\strut} &
\parbox[t]{0.34\textwidth}{\raggedright Excess in perpendicular global-$k_\parallel=0$ velocity; finite-global-$k_\parallel$ velocity and magnetic components are much closer.\strut} &
\parbox[t]{0.16\textwidth}{\raggedright Supported globally; local test pending.\strut} \\
\parbox[t]{0.16\textwidth}{\raggedright Global-zero forcing test (REF1)\strut} &
\parbox[t]{0.24\textwidth}{\raggedright Removing long-coherence forcing suppresses condensation.\strut} &
\parbox[t]{0.34\textwidth}{\raggedright Removing $k_\parallel=0$ velocity forcing suppresses inverse growth.\strut} &
\parbox[t]{0.16\textwidth}{\raggedright Supported for this forcing.\strut} \\
\parbox[t]{0.16\textwidth}{\raggedright Two transfer channels\strut} &
\parbox[t]{0.24\textwidth}{\raggedright Q2D kinetic power transfers inversely; propagating modes cascade forward.\strut} &
\parbox[t]{0.34\textwidth}{\raggedright Global $k_\parallel=0$ velocity grows inversely while finite-$k_\parallel$ velocity and magnetic power remain much closer to equipartition.\strut} &
\parbox[t]{0.16\textwidth}{\raggedright Supported globally; local decomposition pending.\strut} \\
\parbox[t]{0.16\textwidth}{\raggedright Condensate amplitude\strut} &
\parbox[t]{0.24\textwidth}{\raggedright The natural angular dispersion scales as $M_A^2$; self-arrest at a comparable condensate-induced displacement gives weak variation of $V_c/V_A$ with $M_A$.\strut} &
\parbox[t]{0.34\textwidth}{\raggedright IK3R1--3: typical inferred $V_c/V_A\sim0.5$ from the separated-energy estimate.\strut} &
\parbox[t]{0.16\textwidth}{\raggedright Consistent; direct condensate measurement pending.\strut} \\
\parbox[t]{0.16\textwidth}{\raggedright Energy partition\strut} &
\parbox[t]{0.24\textwidth}{\raggedright For condensate domination and weakly varying $V_c/V_A$, $E_B/E_k\propto M_A^2$.\strut} &
\parbox[t]{0.34\textwidth}{\raggedright IK3R1--3: $E_B/E_k\simeq3M_A^2$. Other sequences show similar trends.\strut} &
\parbox[t]{0.16\textwidth}{\raggedright Consistent in the condensating sequence.\strut} \\
\parbox[t]{0.16\textwidth}{\raggedright Build-up/feeding band\strut} &
\parbox[t]{0.24\textwidth}{\raggedright Growth time and amplitude need not scale together.\strut} &
\parbox[t]{0.34\textwidth}{\raggedright IK3R1--3: $t_{\rm sat}\sim3000,600,300$; similar late kinetic levels.\strut} &
\parbox[t]{0.16\textwidth}{\raggedright Consistent; finite-box feeding inferred.\strut} \\
\parbox[t]{0.16\textwidth}{\raggedright Compressibility\strut} &
\parbox[t]{0.24\textwidth}{\raggedright Modest compressibility preserves condensation.\strut} &
\parbox[t]{0.34\textwidth}{\raggedright CK3R1--5 show the same qualitative transition.\strut} &
\parbox[t]{0.16\textwidth}{\raggedright Supported in sampled range.\strut} \\
\hline
\end{tabular}
\end{table*}

The comparisons below explain these entries and identify where the existing simulations constrain an integral combination of the theoretical quantities.  Rather than repeat the numerical methodology of the companion paper, we ask whether the calculations support the revised causal chain: long-coherence feeding, including any phase-coherent oscillating contribution, inverse kinetic transfer and periodic accumulation, coexistence with a propagating MHD cascade, and geometrical self-arrest.  The observed disappearance of the condensate at larger $M_A$ is consistent with the survival crossover $L_{\rm cas}\sim L_{\rm box}$.  Varying $L_{\rm box}/l_{\rm inj}$ isolates this dependence.  Because the crossover is gradual and forcing-dependent, we compare it at scaling level rather than as a sharp threshold.

\subsubsection{Saturated amplitude and energy ratio}

The clearest prediction of equation~(\ref{eq:Vc_general}) is that self-arrest occurs at an order-unity $V_c/V_A$, with the numerical coefficient set by the shape of the natural angular distribution and by where one operationally defines strong suppression.  The mature condensate velocity should therefore vary much less with $M_A$ than the ordinary three-dimensional fluctuation amplitude.  The $k_f\simeq3.3$
sequence shows this behavior.  The three saturated runs have a mean
$v^2\simeq0.34$, while the measured magnetic fluctuation level changes
across the sequence.
The finite-$k_\parallel$ velocity and magnetic components remain close to
equipartition.  Writing the magnetic fluctuation in velocity units as
$b_{3D}=\delta B_{3D}/\sqrt{4\pi\rho}$, the ordinary Alfv\'enic component is
estimated from
$M_A^2\simeq b_{3D}^2/V_A^2\simeq\delta B_{3D}^2/B_0^2$.
With $B_0=V_A=1$, the separated-energy estimate
$(V_c/V_A)^2\simeq v^2-b_{3D}^2$ gives a typical $V_c/V_A\sim0.5$
across the three runs. These estimates assume approximate Alfv\'enic balance
for the separated three-dimensional component. The inferred condensate
amplitude varies by roughly 10--20\% across the runs, while the
three-dimensional contribution varies much more strongly.

The same measurements test the energy partition.  Equation
(\ref{eq:energy_ratio_condensate_general}) predicts that a nearly fixed
$V_c/V_A$ produces an approximately quadratic magnetic-to-kinetic ratio in the
condensate-dominated regime.  For IK3R1--IK3R3 specifically, the revised companion measurements give
\[
\frac{E_B}{E_k}
\simeq
3M_A^2,
\]
consistent with equation~(\ref{eq:energy_ratio_condensate_limit}).  Its revised
Figure~8 shows broadly similar quadratic behavior for the $k_f\simeq10.1$
incompressible sequence and the compressible $k_f\simeq3.3$ sequence, while
the $k_f\simeq1.4$ sequence is shallower, plausibly because the forcing scale
is already close to the box scale.  Thus the
two central observations---a weakly varying large kinetic component and a
nearly quadratic integrated energy ratio---are not separate fits; they are the
paired consequences of equations~(\ref{eq:Vc_general}) and
(\ref{eq:energy_ratio_condensate_general}).

A stronger test is to measure the full distribution of the injection-to-box angle before appreciable condensate growth and then follow how that distribution changes as $V_c$ increases.  Its unperturbed rms width $\sigma_{\theta,0}$ should scale approximately as $M_A^2$, while the inverse feed should decline when the condensate-induced displacement becomes comparable to this measured width.  Plotting the inverse flux against $\delta\theta_c/\sigma_{\theta,0}$ provides a direct test of the proposed self-arrest mechanism without assuming that the angular statistics are exactly Gaussian.  The onset of finite-local-$k_\parallel$ MHD response then tests whether the lost feed is redirected into propagating three-dimensional motions.

\subsubsection{Build-up time}

The final condensate amplitude and the time needed to reach it depend on different physics.  Before strong backreaction,
\begin{equation}
t_{\rm sat}
\sim
\frac{V_{c,\rm sat}^2}
{\langle\varepsilon_{\rm grow}\rangle_{\rm build}},
\label{eq:numtest_tsat}
\end{equation}
which directly relates the build time to the mean inverse power delivered during the growth phase.
The $k_f\simeq3.3$ runs can approach similar late-time kinetic levels while
requiring very different integrations: the companion paper gives saturation
times of order $300$, $600$, and $3000$ as $M_A$ decreases across the three
condensate-bearing runs.  A stationary forward cascade therefore does not
imply that the inverse-transfer component is saturated.

For the lowest-$M_A$ runs the measured power entering the local Q2D response,
$\varepsilon_{\rm Q2D}=f_{\rm Q2D}\varepsilon_{\rm inj}$, is the natural
leading source.  In the intermediate regime the relevant source is instead
$\varepsilon_{\rm feed}=\varepsilon_{\rm Q2D}+\varepsilon_{\rm osc}$;
separating these contributions requires a mode-resolved phase and flux
diagnostic.  The observed increase of build-up time toward smaller $M_A$ is
therefore compatible with a final amplitude that remains nearly fixed: the
accumulation rate and the geometrical arrest amplitude need not have the same
parameter dependence.

\subsubsection{Spectral separation and compressibility}

The Fourier spectra show that the kinetic excess is dynamically distinct from
the ordinary MHD cascade.  Secular growth occurs in the global
$k_\parallel=0$ perpendicular velocity and its peak moves toward smaller
wavenumber, whereas the finite-global-$k_\parallel$ velocity and magnetic
components remain much closer to equipartition.  This is strong evidence for a large-scale velocity component that varies
slowly along the field.  Equations~(\ref{eq:energy_components_condensate}) and
(\ref{eq:MAtot_decomposition}) separate the condensate from the ordinary MHD
component in the \emph{local} magnetic frame.  The corresponding diagnostic is whether the growing large-scale velocity also concentrates at small $|\kloc_\parallel|$ when
conditioned on the scale-dependent local field.

The revised companion paper also contains a particularly useful forcing test,
Run REF1, in which the exact global $k_\parallel=0$ velocity layer is removed
from the forcing while the remaining setup is essentially that of IK3R2.  REF1
shows neither secular growth of the global $k_\parallel=0$ velocity nor a
spectral signature of inverse transfer, and its total kinetic and magnetic
energies remain close to equipartition.  This result strongly supports the
claim that, for the finite Fourier mask used in these simulations, direct
forcing of the exact global $k_\parallel=0$ component is essential to the
condensate observed with this particular forcing mask.
It calibrates the source term for this Fourier-driven sequence, while the
local-field Q2D definition accommodates nonlinear $3D\rightarrow Q2D$
regeneration under other forcing prescriptions.  The result turns the
include/exclude-$k_\parallel=0$ comparison proposed above into an existing
numerical test.

The companion paper now also includes the compressible sequence CK3R1--CK3R5
at $k_f\simeq3.3$.  It shows the same qualitative progression from inverse
kinetic transfer and condensate growth at lower $M_A$ to disappearance of that
behavior at larger $M_A$.  The three-regime picture predicts that increasing
$M_A$ first admits an oscillating feeder population when
$L_{\rm osc}\sim L_{\rm box}$ and only later makes forward MHD processing
efficient when $L_{\rm cas}\sim L_{\rm box}$.  The available sampling does
not separate the two crossover locations, so we compare the progression at
scaling level rather than as sharp thresholds.

\subsubsection{Direct numerical diagnostics}
\label{subsec:numerical_predictions}

The simplified theory suggests a smaller set of direct diagnostics.
\begin{enumerate}
\item Measure the power injected directly into the global $k_\parallel=0$ velocity layer and then repeat the decomposition relative to the scale-dependent local magnetic field.  REF1 already shows that removing the global zero layer suppresses condensation for the companion forcing; the remaining question is how much of that source is genuinely local-Q2D.

\item Measure the discrete low-$k_\parallel$ spectrum in both the global and
local frames as $M_A$ is varied, together with the phase-resolved transfer into
the inverse branch and the forward MHD transfer rate.  Near
$L_{\rm osc}\sim L_{\rm box}$ the lowest propagating band can begin to
contribute without strong phase suppression, whereas near
$L_{\rm cas}\sim L_{\rm box}$ forward processing becomes order unity within
the domain.

\item Measure the kinetic-energy flux of the local-Q2D component directly.  The theory predicts an inverse flux in this component while finite-local-$k_\parallel$ velocity and magnetic fluctuations participate predominantly in the forward MHD cascade.  This is the cleanest test of the two-channel picture.

\item Audit the magnetic response of newly forced Q2D motions.  Magnetic contamination should vanish toward the exact local-Q2D limit and increase as genuine local parallel structure develops.  This directly tests why the Q2D feed is not born as strong MHD turbulence.

\item Test self-arrest by measuring $\theta_{\rm ib}$, the condensate shear $V_c/L_{\rm box}$, and the distributions of local $\varkappa_\parallel$ at $l_{\rm inj}$ and $L_{\rm box}$ through saturation.  The inverse feed should decline when the condensate-induced change of the injection-to-box angle becomes comparable to the unperturbed rms width $\sigma_{\theta,0}\sim M_A^2$.  The same diagnostic should test whether the lost feed appears as finite-local-$\varkappa_\parallel$ propagating power, as expected when turbulent reconnection redirects the mismatched structures into the three-dimensional cascade.

\item Vary $L_{\rm box}/l_{\rm inj}$ and the forcing mask independently.
The theory predicts a lower oscillating-feed crossover
$M_{A,\rm osc}\sim l_{\rm inj}/L_{\rm box}$ and an upper survival crossover
$M_{A,c}\sim(l_{\rm inj}/L_{\rm box})^{1/2}$.  Resolving both scalings would
test whether oscillating feeding precedes the loss of the condensate to
finite-box MHD processing.
\end{enumerate}

The correlation factor $F$ and the leading $M_A^2$ ordering of the natural angular dispersion are testable predictions of the self-arrest model.  The existence of the Q2D inverse-transfer channel follows independently from the long-coherence velocity dynamics.

\section{Relation to Earlier Work}
\label{subsec:comparison_earlier}

The present interpretation differs from earlier work mainly in separating and focusing on the effect of
inverse kinetic transfer. We separate this  from the effects of forcing and boundary conditions. 

\noindent\textit{Alexakis 2011.}
\citet{Alexakis2011} demonstrated inverse kinetic transfer in
anisotropic MHD and thereby established the basic inverse transfer.  The present paper addresses the additional late-time question of condensate saturation through the injection-to-box local-field mismatch.

\noindent\textit{Two-dimensional MHD and the magnetic suppression of inverse energy transfer.}
The inverse branch is predominantly hydrodynamic, whereas generic two-dimensional MHD has different cascade properties.  Classical two-dimensional MHD has a
forward total-energy tendency and an inverse cascade of magnetic-potential
variance \citep{Pouquet1978,BiskampBremer1994}.  More directly relevant to the
present velocity problem, \citet{SeshasayananEtAl2014} and
\citet{SeshasayananAlexakis2016} showed that adding magnetic forcing to a
mechanically driven 2D flow progressively suppresses the inverse energy flux
and can replace it by a forward one.  The companion simulations avoid this
ambiguity empirically because their inverse-cascading $k_\parallel=0$
component is overwhelmingly kinetic.  The main theory therefore treats
magnetic contamination of the Q2D branch as a possible loss mechanism rather
than as the source of the observed inverse transfer.

%\begin{revision}
\noindent\textit{Inverse transfer of magnetic helicity.}
An inverse transfer of magnetic helicity can occur when net magnetic helicity
is present or injected \citep{FrischEtAl1975,AlexakisMininniPouquet2006}. We consider non-helical driving, as is the case in 
the companion simulations.
The observed inverse transfer occurs in the locally Q2D kinetic velocity
component rather than in a helical magnetic component. 
%\end{revision}

\noindent\textit{Santos-Lima et al. 2021.}
The anisotropic Fourier forcing of \citet{SantosLima2021} suppresses direct
excitation near the relevant Q2D motions and yields much smaller kinetic
excess.  This is consistent with a reduced direct Q2D feed, but it does not
show that the nonlinear $3D\rightarrow Q2D$ route is absent.  The latter can
still operate while remaining too weak or too short-lived to
build a strong box-scale condensate.

\noindent\textit{Lazarian et al. 2025.}
\citet{LazarianEtAl2025} established two important numerical properties of
the kinetic--magnetic energy disparity in sub-Alfv\'enic turbulence.  First,
the excess depends on how the turbulence is driven: it is prominent for
velocity driving and differs strongly when the fluctuations are driven
magnetically.  This already showed that the disparity is not a universal
property of sub-Alfv\'enic MHD turbulence, but is tied to the response to the
driving.  Second, the excess persists independently of compressibility,
showing that it is not produced by compressive motions or shocks but is a
more fundamental feature of simulations of velocity-driven sub-Alfv\'enic
turbulence.  These numerical results remain important constraints on any
physical explanation of the excess.

In that work we attempted to explain the disparity by placing a substantial
part of the driven kinetic energy in essentially hydrodynamic motions along
the local magnetic field.  Such motions contribute to the velocity dispersion
while bending the field only weakly, and therefore appeared to provide a
natural way of obtaining a kinetic excess.  This interpretation also followed
the physical picture adopted in numerical studies of highly magnetized,
supersonic molecular-cloud turbulence, which identify velocity gradients and
shocks propagating along the mean magnetic field as a hydrodynamical component
of the turbulent flow \citep{BeattieEtAl2020,BeattieEtAl2021}.

The present work changes the interpretation, not those numerical findings.
The decomposition developed here gives a different explanation.  The magnetic
fluctuation energy associated with the three-dimensional MHD turbulence is of
the expected order relative to the energy injected into that component.  The
large excess of kinetic energy instead resides predominantly in perpendicular
Q2D motions that undergo inverse transfer and accumulate in the finite
periodic box.  Thus the numerical energy disparity does not require a dominant
field-parallel hydrodynamic component.  Our earlier interpretation arose from
assigning the total simulated velocity to the MHD turbulence without
separating this Q2D contribution.  Once the condensate is filtered out, the
remaining three-dimensional component is the appropriate one for comparison
with astrophysical MHD turbulence.

\noindent\textit{Skalidis et al. 2026 simulations and the earlier $M_A^2$ relation.}
The quadratic relation discussed in this subsection should not be confused with the geometrical $M_A^2$ scalings above.  Here it results from comparing the Alfv\'en Mach number of the three-dimensional MHD component with a total-velocity Mach number that also contains the condensate.  The recent low-$M_A$ calculations of \citet{SkalidisEtAl2026} show that the
integrated kinetic--magnetic ratio need not follow the old quadratic
compilation, emphasizing sensitivity to dynamical state and forcing.  The
earlier compilation \citep{SkalidisEtAl2021,Skalidis2023} nevertheless gives
an important constraint.  If the Alfv\'enic component satisfies
$\delta B/B_0\simeq M_A$ while empirically
$\delta B/B_0\simeq M_{A,{\rm tot}}^2$, then
\begin{equation}
M_A\simeq M_{A,{\rm tot}}^2,
\label{eq:skalidis_MA_mapping}
\end{equation}
and
\begin{equation}
\frac{E_B}{E_k}
\simeq
\frac{M_A^2}{M_{A,{\rm tot}}^2}
\simeq
M_{A,{\rm tot}}^2.
\label{eq:skalidis_energy_mapping}
\end{equation}
This follows naturally when a largely kinetic condensate raises the total
velocity while the propagating component remains approximately Alfv\'enic.
The compilation combines different numerical setups, so the relation is best interpreted as a constraint on how condensate-contaminated total velocities map onto the three-dimensional MHD component.

\section{Discussion}
\label{sec:discussion}

\subsection{Periodic simulations and astrophysical relevance}
\label{subsec:numerical_relevance}

Periodic confinement is essential to the velocity condensate predicted here.
In an open astrophysical system, inverse-transferred motions can leave the
region instead of accumulating at a box scale.  The condensate should
therefore be separated from the three-dimensional component before periodic
simulations are compared with astrophysical turbulence, including in
star-formation applications.

\subsection{Which Alfv\'en Mach number is astrophysically relevant?}
\label{subsec:relevant_MA}

For the MHD cascade the relevant Alfv\'en Mach number is that of the ordinary
three-dimensional component,
\begin{equation}
M_A=\frac{v_{3D}}{V_A},
\label{eq:MA_relevant}
\end{equation}
with the usual meaning of sub-Alfv\'enic turbulence.  A value inferred from the
total rms velocity instead mixes this component with the Q2D condensate,
\begin{equation}
v_{\rm rms}^2 \simeq v_{3D}^2+V_c^2,
\label{eq:vrms_condensate}
\end{equation}
 Numerical scalings parameterized by total-velocity $M_A$ can consequently
be misleading due to a finite-box bias.  
Filtering the condensate provides a way to obtain the physically relevant $M_A$ and the
relevant three-dimensional MHD statistics.

\subsection{Astrophysical interpretation and DCF}
The distinction between the periodic condensate and the filtered three-dimensional MHD component is especially important for astrophysical inference.

This distinction is important for the Davis--Chandrasekhar--Fermi (DCF)
method \citep{Davis1951,ChandrasekharFermi1953}.  We claim that it is numerical kinetic excess that motivated the Skalidis--Tassis (ST)
modification \citep{SkalidisTassis2021} of the DCF. As we explain its origin due to
velocity condensation in periodic boxes, the existing numerical simulations do not justify this modification until the contribution of the velocity condensate is filtered out.  Indeed, our companion numerical study shows that the three-dimensional component 
remains approximately Alfv\'enic while the condensate increases the kinetic
energy without a corresponding magnetic-energy increase.  Once the condensate
is separated from that three-dimensional component, we expect the DCF relations to be adequate. 

\section{Summary}
\label{sec:summary}

The main results of this paper can be summarized as follows.

\begin{itemize}
\item Periodic boundaries can qualitatively change sub-Alfv\'enic turbulence.
Motions that would not remain confined in an unbounded system can be retained
and accumulated at the largest available perpendicular scale.

\item Velocity driving supplies long-parallel-coherence, locally Q2D kinetic
motions.  In a periodic domain these motions can feed an inverse perpendicular
transfer and build a predominantly kinetic box-scale condensate.  
 Finite-box survival and its upper crossover are given by
equations~(\ref{eq:Lcas_survival})--(\ref{eq:survival_condition}) and
(\ref{eq:MAc_survival}), respectively.

\item Before appreciable condensate shear, stationary sub-Alfv\'enic
turbulence maintains a natural distribution of relative directions between
the injection- and box-scale coarse-grained magnetic fields.   The rms angular
dispersion is defined in equation~(\ref{eq:sigma_theta_def}) and estimated in
equation~(\ref{eq:theta_box}).   This dispersion is part of the self-sustained
turbulent geometry that permits Q2D motions at different scales to remain
dynamically connected.

\item As the condensate grows, its shear changes this pre-existing
inter-scale angular distribution  according to
equation~(\ref{eq:shear_angular_displacement}).  Feeding declines when the
condensate-induced angular displacement approaches the natural rms width and
becomes strongly suppressed at the self-arrest condition given by
equation~(\ref{eq:saturation_general}).

\item  The arrested condensate amplitude for the cubic domain is given by
equation~(\ref{eq:Vc_general}).  The arrested velocity is only weakly
dependent on the Alfv\'en Mach number at fixed box geometry.

\item  Adding the nearly Alfv\'en-Mach-number-independent kinetic condensate to
the measured kinetic energy produces the conditional magnetic-to-kinetic
energy relation given by equation~(\ref{eq:energy_ratio_quadratic_main}).
This is a periodic-box
effect superposed on otherwise ordinary three-dimensional MHD turbulence.
It does not justify modifying the Davis--Chandrasekhar--Fermi technique on
the basis of an energy ratio contaminated by the condensate.

\end{itemize}

\section*{}
%\begin{acknowledgments}
A.L. acknowledges the support of NSF grant AST 2307840 and NASA grant 80NSSC25K0067. 
JC's work was supported by the National Research Foundation of Korea(NRF) grant 
funded by the Korea government(MSIT) (RS-2026-25492565).
The figures in the paper were prepared with the help of ChatGPT graphic tools.
%\end{acknowledgments}

\appendix

\section{Non-Cubic Boxes, Anisotropic Injection, and Alternative Driving}
\label{app:alternative_forcing}

The companion simulations use isotropic Fourier-shell velocity forcing, while
the condensate mechanism requires long-parallel-coherence velocity rather
than Fourier forcing itself.  This appendix gives the corresponding scalings
for localized or anisotropic driving and for non-cubic boxes.

\subsection{Localized real-space driving}
\label{app:localized_driving_short}

Let a random localized force have parallel correlation length
$l_{f,\parallel}$ in a domain of length $L_{\rm box,\parallel}$.  Averaging
many independent forcing elements along the field reduces, but does not
eliminate, its statistical long-coherence component, so real-space driving
can directly supply local-Q2D motions without imposing an exact global
$k_\parallel=0$ harmonic.  Its finite-$k_\parallel$ response also samples
the same three regimes as the main text: components with
$L_{\rm box}<L_{\rm osc}$ are effectively nonpropagating feeders,
components with $L_{\rm osc}<L_{\rm box}<L_{\rm cas}$ can oscillate while
still contributing to the feed, and components with
$L_{\rm cas}\lesssim L_{\rm box}$ are efficiently processed by the forward
MHD cascade.  Real-space-driven periodic simulations can therefore form the
same velocity condensate.  The forcing prescription sets the power in the
feeder population, which can be measured directly.

\subsection{Anisotropic forcing and a non-cubic box}

For a general Fourier forcing spectrum, the direct Q2D fraction is the
fraction of injected power whose local parallel coherence satisfies the Q2D
criterion.  It therefore depends on the forcing geometry as well as $M_A$.
For an anisotropic weak outer scale, define
\begin{equation}
\chi_{\rm inj}
\equiv
\frac{v_{\rm inj,3D}l_{\rm inj,\parallel}}
{V_A l_{\rm inj,\perp}}<1 .
\label{eq:chi_inj_app}
\end{equation}
The weak-to-strong transition occurs at
\begin{equation}
l_{\rm trans,\perp}
\sim l_{\rm inj,\perp}\chi_{\rm inj}^2,
\label{eq:ltrans_aniso_app}
\end{equation}
and the corresponding finite-box comparison is
\begin{equation}
\Pi_{\rm box}
\equiv
\frac{L_{\rm box,\parallel}}{l_{\rm inj,\parallel}}
\chi_{\rm inj}^{2}.
\label{eq:Pi_box_app}
\end{equation}
Substantial survival of the Q2D-capable supply is favored when
$\Pi_{\rm box}\ll1$.
For isotropic injection,
$\chi_{\rm inj}=M_A$, recovering the main-text comparison.

The condensate strain is set by $L_{\rm box,\perp}$, while parallel
communication scales with $L_{\rm box,\parallel}/V_A$.  Thus
\begin{equation}
\delta\alpha_{\parallel,\rm inj}^{(\rm aniso)}
\sim
\theta_{\rm ib}^{(\rm aniso)}
\frac{V_c}{V_A}
\frac{L_{\rm box,\parallel}}{L_{\rm box,\perp}},
\label{eq:generated_parallel_variation_anisotropic_app}
\end{equation}
Comparing this change with the natural angular dispersion gives
\begin{equation}
\frac{V_{c,\rm sh}^{(\rm aniso)}}{V_A}
\sim
\frac{L_{\rm box,\perp}}{L_{\rm box,\parallel}}.
\label{eq:Vc_anisotropic_app}
\end{equation}
Forcing anisotropy therefore changes the
direct slow-sector power and the weak-cascade parameter, while box anisotropy
changes both parallel mode spacing and the shear/communication lever arm.

\section{Finite-Box Survival and the Upper-$M_A$ Crossover}
\label{app:q2d_survival}

We assume weak sub-Alfv\'enic interactions at the injection scale, $v_{\rm inj,3D}=M_A V_A$, with the isotropic cubic-box specialization used in the main calculation.  Appendix~\ref{app:alternative_forcing} gives the corresponding anisotropic and non-cubic generalization.  Order-unity numerical factors depend on the forcing mask and Fourier convention.

This appendix gives the weak-cascade estimate underlying the finite-box survival criterion.  The forcing and local geometry determine the Q2D-capable supply; the calculation here asks whether finite-parallel-structure motions can undergo an order-unity forward MHD cascade within the available parallel extent of the box.  The propagating harmonics remain discrete, and the comparison below is between a nonlinear processing length and the box length, not between fictitious sub-box wave frequencies.

For a finite-$k_\parallel$ weak Alfv\'enic fluctuation, the perpendicular nonlinear time is
\begin{equation}
\tau_{\perp,\rm Q2D}\sim\frac{l_{\rm inj}}{v_{\rm Q2D}}.
\label{eq:app_tau_perp}
\end{equation}
For the reference scaling estimate we take $v_{\rm Q2D}$ to be of the same order as the injection-scale three-dimensional amplitude $v_{\rm inj,3D}=M_AV_A$.  If the forcing supplies a smaller Q2D response, the perpendicular clock retains $v_{\rm Q2D}/v_{\rm inj,3D}$ explicitly.  This is the clock for the hydrodynamic-like perpendicular dynamics that can transfer kinetic energy inversely.  Ordinary sub-Alfv\'enic MHD turbulence is weak at the same scale.  A single collision changes a wave packet only slightly, so many interactions are required for an order-unity forward cascade.  Because the fractional change in one weak interaction is $O(M_A)$ at isotropic sub-Alfv\'enic injection, an order-unity cascade requires the cumulative random-walk effect of many interactions.  The resulting standard weak-turbulence estimate is
\begin{equation}
t_{\rm cas}\sim\frac{l_{\rm inj}}{V_AM_A^2},
\qquad
L_{\rm cas}\equiv V_At_{\rm cas}
\sim\frac{l_{\rm inj}}{M_A^2}.
\label{eq:app_Lcas_recovered}
\end{equation}
The $M_A^{-2}$ in $L_{\rm cas}$ therefore comes from cumulative weak-wave processing.  $L_{\rm cas}$ is simply the Alfv\'enic distance accumulated during one weak-MHD cascade time.  It is not the parallel size of a Q2D structure and it does not define the natural angular dispersion.

The Alfv\'enic distance traveled during the same perpendicular turnover is
\begin{equation}
L_{\rm osc}\equiv V_A\tau_{\perp,\rm Q2D}
\sim \frac{l_{\rm inj}}{M_A},
\label{eq:app_Losc}
\end{equation}
for the reference scaling $v_{\rm Q2D}\sim M_AV_A$.  Thus
\begin{equation}
\frac{L_{\rm cas}}{L_{\rm osc}}
\sim
\frac{t_{\rm cas}}{\tau_{\perp,\rm Q2D}}
\sim\frac{1}{M_A}\gg1 .
\label{eq:app_two_clocks}
\end{equation}
$L_{\rm osc}$ is not a new parallel correlation length.  It is the distance
an Alfv\'enic signal travels while the Q2D motion changes by order unity and
therefore identifies when a finite-$k_\parallel$ response can execute an
order-unity phase oscillation during that interaction.  The locally Q2D
velocity can consequently evolve rapidly while the competing weak-MHD
forward cascade accumulates only gradually.

\subsection{Why the finite box matters}

The periodic parallel domain introduces a second time,
\begin{equation}
t_{A,\rm box}\sim\frac{L_{\rm box}}{V_A},
\end{equation}
and a discrete global Alfv\'en spectrum,
\begin{equation}
\omega_{A,n}\sim n\frac{V_A}{L_{\rm box}},
\qquad n=0,\pm1,\ldots,
\label{eq:app_box_frequencies}
\end{equation}
where the precise Fourier convention is immaterial for the scaling.  The $n=0$ harmonic is a genuine zero-frequency component.  The $n\ne0$ harmonics are genuine oscillating Alfv\'enic components.  A finite box does not make those modes nonpropagating.

The survival comparison is purely temporal: can the allowed propagating population accumulate an order-unity nonlinear change during the Alfv\'en crossing time of the finite parallel domain?  Using $t_{A,\rm box}=L_{\rm box}/V_A$ and $L_{\rm cas}=V_A t_{\rm cas}$ gives
\begin{equation}
\frac{t_{A,\rm box}}{t_{\rm cas}}
\sim
\frac{L_{\rm box}}{L_{\rm cas}}
\sim
\frac{L_{\rm box}}{l_{\rm inj}}M_A^2.
\label{eq:app_Xi_crossover}
\end{equation}
The discrete frequency spacing establishes which propagating harmonics exist, but it is not the cause of this nonlinear survival condition.  When
\begin{equation}
L_{\rm cas}\gg L_{\rm box},
\label{eq:app_survival_condition}
\end{equation}
the ordinary weak-MHD cascade requires much longer than a box Alfv\'en time to produce an order-unity spectral transfer.  Oscillating modes can cross the periodic domain many times during $t_{\rm cas}$; their repeated oscillation is entirely compatible with the survival condition.  What is slow is their cumulative \emph{cascade}, not their propagation.

This is the finite-box survival condition relevant to the condensate.  Fourier forcing continually supplies a Q2D-capable kinetic population, while the Q2D perpendicular dynamics operate rapidly.  The condition $L_{\rm cas}\gg L_{\rm box}$ means that an allowed propagating fluctuation accumulates less than an order-unity weak-MHD nonlinear change during one box Alfv\'en crossing.  The supplied Q2D fraction and the fraction of oscillating modes that join the inverse branch are separate forcing and triad-coupling quantities.  We therefore write the power available to the inverse branch schematically as
\begin{equation}
\varepsilon_{\rm inv,eff}
=f_{\rm surv}
\left(\varepsilon_{\rm Q2D}+\varepsilon_{\rm osc}\right),
\label{eq:app_eps_inv}
\end{equation}
where $\varepsilon_{\rm osc}$ includes only the phase-coherent part of the
oscillating population and $f_{\rm surv}$ describes survival against
subsequent MHD processing.  A finite surviving feeder power is sufficient for
condensation, and its forcing-dependent partition can be measured directly.

This resembles the finite-size 2D physics discussed by \citet{Nazarenko2007}, with the important difference that our Q2D component is defined in the local magnetic frame.

\subsection{Oscillating feeders in the intermediate regime}

The condition $L_{\rm cas}\gg L_{\rm box}$ does not imply that every
oscillating Alfv\'en wave feeds the condensate.  For a triad that couples two
finite-$k_\parallel$ fluctuations to a $k_\parallel=0$ daughter,
$p_\parallel=-q_\parallel$, the Alfv\'enic phase mismatch is, at scaling
accuracy,
\begin{equation}
|\Delta\omega|\sim 2V_A|p_\parallel|.
\label{eq:app_phase_mismatch}
\end{equation}
Its finite-time nonlinear contribution contains
\begin{equation}
\int_0^t e^{-i\Delta\omega t'}dt'
=
t\,e^{-i\Delta\omega t/2}
\,\mathrm{sinc}\!\left(\frac{\Delta\omega t}{2}\right).
\label{eq:app_triad_sinc}
\end{equation}
Here $\mathrm{sinc}(x)\equiv \sin x/x$.
For the lowest propagating box harmonic,
$|p_\parallel|\sim L_{\rm box}^{-1}$ up to the Fourier convention.  Taking
the interaction time to be the Q2D turnover
$\tau_{\perp,\rm Q2D}\sim l_{\rm inj}/(M_AV_A)$ therefore gives
\begin{equation}
|\Delta\omega|\tau_{\perp,\rm Q2D}
\sim
O\!\left(\frac{l_{\rm inj}}{M_A L_{\rm box}}\right)
=
O\!\left(\frac{L_{\rm osc}}{L_{\rm box}}\right).
\label{eq:app_phase_Losc}
\end{equation}

Thus $L_{\rm osc}\gtrsim L_{\rm box}$ implies strong phase averaging of the
lowest finite-$k_\parallel$ contribution, leaving the nonpropagating/local-Q2D
feed dominant.  Once $L_{\rm osc}\lesssim L_{\rm box}$, the lowest genuine
Alfv\'enic harmonics accumulate only an order-unity phase during a Q2D
turnover, so their secular coupling is no longer parametrically suppressed.
At the same time, if $L_{\rm box}<L_{\rm cas}$, their cumulative weak cascade
is still too slow to process them efficiently.  This identifies the
intermediate regime
\begin{equation}
L_{\rm osc}<L_{\rm box}<L_{\rm cas},
\label{eq:app_oscillating_regime}
\end{equation}
in which oscillating modes can supplement the nonpropagating condensate feed.

Equation~(\ref{eq:app_phase_Losc}) establishes the absence of strong phase
suppression, not the fraction of oscillating-mode power that reaches the
condensate.  That efficiency depends on triad amplitudes, polarization,
forcing spectrum, and local geometry.  Rapidly oscillating modes remain
phase averaged, so the entire weak-wave population should not be identified
with the condensate feed.

\subsection{Upper-$M_A$ crossover}

Increasing $M_A$ first brings the oscillating response into the box when
$L_{\rm osc}\sim L_{\rm box}$, giving
\begin{equation}
M_{A,\rm osc}
\sim
\frac{l_{\rm inj}}{L_{\rm box}}.
\label{eq:app_MAosc}
\end{equation}
This is not a condensate cutoff: it marks the entrance to the mixed
nonpropagating-plus-oscillating feeding regime.  At still larger $M_A$,
$L_{\rm cas}$ decreases to the box size and ordinary MHD processing becomes
effective,
\begin{equation}
L_{\rm cas}\sim L_{\rm box},
\end{equation}
which gives
\begin{equation}
M_{A,c}
\sim
\left(\frac{l_{\rm inj}}{L_{\rm box}}\right)^{1/2}.
\label{eq:app_MAc}
\end{equation}
The disappearance of the condensate need not be an infinitely sharp
transition.  Equation~(\ref{eq:app_MAc}) is therefore best regarded as the
upper finite-box crossover scaling.

The physical statement is simple.  At the smallest $M_A$, the inverse branch
is fed predominantly by the nonpropagating/local-Q2D population.  As $M_A$
rises through $L_{\rm osc}\sim L_{\rm box}$, the lowest oscillating
harmonics can supplement that feed without yet being efficiently cascaded.  At
still larger $M_A$, $L_{\rm cas}$ approaches $L_{\rm box}$ and the forward
MHD cascade can substantially reduce the surviving supply to the condensate.

This completes the survival stage.  The role of $L_{\rm cas}$ ends here.  The eventual saturation of an already established condensate is controlled instead by the condensate-induced change of the natural inter-scale angular distribution derived in the next appendix.

\section{Q2D Supply and Induction}
\label{app:q2d_local_gate}
\label{app:q2d_feed_supply}

This appendix derives the geometrical statements used in the main text.  The essential point is that the MHD equations couple a velocity structure to the magnetic field through derivatives along the \emph{local} field.  A coherent tilt of that field can therefore be removed by a rotation of coordinates, whereas a differential change of field direction across the structure cannot.  The latter generates a genuine parallel derivative and supplies the natural width of the Q2D feeding gate.

\subsection{Local Q2D geometry and differential field direction}

Taking the ideal inertial-range part of
equations~(\ref{eq:mhd_momentum_main}) and
(\ref{eq:mhd_induction_main}), denote the magnetic field in velocity units
by $\bm B$ within this Appendix.  Then
\begin{align}
\frac{D\bm v}{Dt} &= -\bm\nabla P + (\bm B\!\cdot\!\bm\nabla)\bm B, \\
\frac{D\bm B}{Dt} &= (\bm B\!\cdot\!\bm\nabla)\bm v,
\end{align}
with $\bm\nabla\!\cdot\!\bm v=\bm\nabla\!\cdot\!\bm B=0$.  Writing $\bm B=B\hat{\bm b}$ shows that both field-line stretching and magnetic tension involve the operator
\begin{equation}
\nabla_{\parallel,\rm loc}\equiv \hat{\bm b}\!\cdot\!\bm\nabla .
\label{eq:app_local_parallel_operator}
\end{equation}
A velocity structure is therefore exactly Q2D with respect to a locally uniform field when
\begin{equation}
\nabla_{\parallel,\rm loc}\bm v=0.
\label{eq:app_q2d_local_condition}
\end{equation}
In this limit the guide-field induction of a magnetic counterpart vanishes.  The absence of a local parallel derivative, rather than alignment with a fixed box axis, is the relevant dynamical condition.

Let $\hat{\bm b}_c$ be constant over the velocity structure and let a constant rotation $R$ take the box-parallel unit vector $\hat{\bm z}$ into $\hat{\bm b}_c$.  In the rotated coordinates $(x',y',z')$, a Q2D velocity has
\begin{equation}
\bm v=\bm v(x',y'),
\qquad
\partial_{z'}\bm v=0.
\end{equation}
Because $R$ is constant,
\begin{equation}
\hat{\bm b}_c\!\cdot\!\bm\nabla=\partial_{z'},
\end{equation}
and hence
\begin{equation}
\hat{\bm b}_c\!\cdot\!\bm\nabla\bm v=0
\label{eq:app_coherent_tilt_exact}
\end{equation}
exactly, independent of the angle between $\hat{\bm b}_c$ and the box axis.

For a small coherent tilt $\bm\theta_c\perp\hat{\bm z}$, the same cancellation can be seen explicitly.  To first order,
\begin{equation}
\hat{\bm b}_c\!\cdot\!\bm\nabla
=\partial_z+\bm\theta_c\!\cdot\!\bm\nabla_\perp+O(\theta_c^2).
\end{equation}
A field-following pattern can be written as $\bm v=\bm v(\bm x_\perp-\bm\theta_c z)$, so
\begin{equation}
\partial_z\bm v=-\bm\theta_c\!\cdot\!\bm\nabla_\perp\bm v+O(\theta_c^2).
\end{equation}
The two $O(\theta_c)$ terms cancel in $\hat{\bm b}_c\!\cdot\!\bm\nabla\bm v$.  Thus the familiar coherent $O(M_A)$ Alfv\'enic tilt merely rotates the local Q2D frame and cannot by itself open a forward MHD cascade.

Now decompose the actual local direction as
\begin{equation}
\hat{\bm b}(\bm x)=\hat{\bm b}_c+\delta\hat{\bm b}(\bm x),
\qquad
|\delta\hat{\bm b}|\ll1,
\end{equation}
where $\hat{\bm b}_c$ is the coherently tilted direction followed by the Q2D velocity structure.  Using equation~(\ref{eq:app_coherent_tilt_exact}),
\begin{align}
\hat{\bm b}\!\cdot\!\bm\nabla\bm v
&=\hat{\bm b}_c\!\cdot\!\bm\nabla\bm v
 +\delta\hat{\bm b}\!\cdot\!\bm\nabla\bm v \\
&\simeq \delta\hat{\bm b}_\perp\!\cdot\!\bm\nabla_\perp\bm v .
\label{eq:app_differential_parallel_derivative}
\end{align}
For a perpendicular scale $l_\perp$ this gives
\begin{equation}
|\nabla_{\parallel,\rm loc}v|
\sim \delta\theta_{\rm diff}\frac{v_l}{l_\perp},
\qquad
\frac{k_{\parallel,\rm eff}}{k_\perp}
\sim\delta\theta_{\rm diff}.
\label{eq:app_keff_diff_tilt}
\end{equation}
Unlike the coherent tilt, $\delta\theta_{\rm diff}$ cannot be removed by one rotation because the field direction changes across the structure.  Equation~(\ref{eq:app_differential_parallel_derivative}) then activates both induction and magnetic tension.  It is this genuine local parallel derivative that allows the velocity power to couple to the ordinary forward MHD cascade.

\subsection{Sub-Alfv\'enic scaling of the natural angular dispersion}

For isotropically injected sub-Alfv\'enic turbulence, the weak cascade becomes strong at
\begin{equation}
l_{\rm tr}\sim l_{\rm inj}M_A^2,
\end{equation}
with
\begin{equation}
v_{\rm tr}\sim V_A M_A^2.
\end{equation}
At the weak-to-strong transition the ordinary MHD component has an Alfv\'ic magnetic response, $\delta B_{\rm tr}/B_0\sim v_{\rm tr}/V_A$.  The differential field-direction variation associated with that transition therefore has the ordering
\begin{equation}
\delta\theta_{\rm diff}
\sim \frac{\delta B_{\rm tr}}{B_0}
\sim \frac{v_{\rm tr}}{V_A}
\sim M_A^2.
\label{eq:app_diff_tilt_MA2}
\end{equation}
Here the $M_A^2$ enters through the transition amplitude $v_{\rm tr}$ and the local-field geometry.  It is not obtained from the weak-cascade frequency broadening, even though that broadening also scales as $M_A^2$.  This transition-scale result establishes the natural magnitude of the first non-common differential angular variation; it is not identified with a transition-scale fluctuation contained in the injection-scale coarse-grained field.  Section~\ref{subsec:angular_mismatch} shows separately that the common $O(M_A)$ rotation cancels between the injection- and box-scale local frames, so their residual mismatch cannot be promoted above the $O(M_A^2)$ ordering.  We therefore identify this differential angular ordering with the natural rms dispersion of the inter-scale magnetic geometry, $\sigma_{\theta,0}\sim M_A^2$.  This is a geometrical scaling statement, not a resonance-broadening criterion.  It fixes the $M_A$ ordering rather than an exact numerical distribution, and $L_{\rm cas}$ does not enter it.

Having defined local Q2D geometrically, we now ask how mechanical Fourier forcing supplies that population.  This supply step is distinct from the subsequent finite-box survival problem.

\subsection{Why velocity forcing can supply a predominantly kinetic Q2D component}

The induction equation makes the basic physics transparent.  With the fluctuating magnetic field written in velocity units,
\begin{equation}
\partial_t{\bm b}=V_A\partial_{\parallel,\rm loc}{\bm v}
+({\bm b}\!\cdot\!\nabla){\bm v}
-({\bm v}\!\cdot\!\nabla){\bm b}.
\label{eq:app_induction_q2d}
\end{equation}
Consider a newly forced velocity component with no corresponding newly forced magnetic component.  For an exact local Q2D motion,
\begin{equation}
\partial_{\parallel,\rm loc}{\bm v}=0.
\end{equation}
At the instant at which that velocity is supplied, the guide-field induction term therefore vanishes.  More generally, if the derivative is taken along the full local field, the stretching source is $\bm B\!\cdot\!\nabla\bm v$ and vanishes for an exactly local-Q2D velocity structure.  Pre-existing magnetic fluctuations can still be advected by the new velocity, but this is not the same as creating an order-unity Alfv\'enic magnetic partner for the newly forced motion.  Mechanical forcing can consequently place kinetic energy directly into the local Q2D sector without an obligatory simultaneous magnetic injection.

At the edge of the geometrical Q2D gate, induction over one perpendicular turnover remains subdominant.  Thus the $M_A^2$ gate characterizes differential local-field geometry, whereas the broader $M_A$ scale marks order-unity one-turnover magnetization.  The two thresholds should not be identified.

The nonlinear leakage depends on the forcing and local geometry.  Once a magnetic perturbation associated with the new motion exists, nonlinear stretching can modify it on a perpendicular turnover time; pre-existing magnetic structure can also be advected.  The robust result is that an exactly local-Q2D mechanical velocity input has no compulsory local-field stretching source $\bm B\!\cdot\!\nabla\bm v$.  As genuine local parallel variation is introduced, induction and tension turn on continuously, producing a kinetic-to-MHD crossover.

For the discrete Fourier forcing used in the companion simulations, the exact global $k_\parallel=0$ layer contains a finite number of forced modes and can therefore receive a finite fraction of the injected kinetic power.  This global zero harmonic is a particularly clean non-wave seed, while the full local Q2D population is defined by weak variation along the scale-dependent local magnetic field.  The theory uses the finite kinetic flux supplied through this local Q2D gate, whose value is set by the forcing.

\section{Differential Local-Field Mismatch and Self-Arrest by Shear}
\label{app:angular_mismatch}
\label{app:q2d_self_arrest}

The condensate and the injection-scale Q2D motions are defined relative to
magnetic fields coarse-grained on different scales.  Their relevant mismatch
is therefore the angle between two \emph{local} field directions, not the
angle of either field relative to the global guide field.  Schematically,
\begin{align}
\hat{\bm b}_{\rm inj}
&=\hat{\bm b}_0+\delta\bm b^{(1)}
 +\delta\bm b_{\rm inj}^{(2)}+\cdots,\\
\hat{\bm b}_{\rm box}
&=\hat{\bm b}_0+\delta\bm b^{(1)}
 +\delta\bm b_{\rm box}^{(2)}+\cdots .
\end{align}
The common first-order tilt $\delta\bm b^{(1)}=O(M_A)$ merely rotates both
frames and cancels from their difference,
\begin{equation}
\hat{\bm b}_{\rm inj}-\hat{\bm b}_{\rm box}
=
\delta\bm b_{\rm inj}^{(2)}
-\delta\bm b_{\rm box}^{(2)}
+O(M_A^3).
\label{eq:common_tilt_cancel}
\end{equation}
Thus the first non-common direction variation is naturally $O(M_A^2)$; the
weak sub-Alfv\'enic transition-scale estimate gives
$\delta B_{\rm tr}/B_0\sim v_{\rm tr}/V_A\sim M_A^2$.  Coarse graining cannot
promote this residual mismatch back to $O(M_A)$.

For a simple estimate of the finite box-size dependence, let the residual
direction over each injection-scale parallel element be
$\bm\vartheta_j$, with zero mean and
\begin{equation}
\left\langle |\bm\vartheta_j|^2\right\rangle
=
M_A^4 .
\label{eq:vartheta_element_variance}
\end{equation}
The $M_A^2$ rms amplitude is the elementary weak-turbulence directional
wandering after the common $O(M_A)$ rotation has been removed.  We now make
the explicit simplifying assumption that elements separated by
$l_{\rm inj}$ are statistically independent.  A box of parallel extent
$L_{\rm box}$ then contains
\begin{equation}
N\sim\frac{L_{\rm box}}{l_{\rm inj}}
\label{eq:N_independent_elements}
\end{equation}
such elements.  The injection-scale direction samples one element, say
$\bm\vartheta_1$, whereas the box-scale direction contains their average,
\begin{equation}
\overline{\bm\vartheta}_{\rm box}
=
\frac{1}{N}\sum_{j=1}^{N}\bm\vartheta_j .
\label{eq:box_direction_average}
\end{equation}
The two directions are therefore correlated: $\bm\vartheta_1$ is itself one
term in the box average.  Consequently,
\begin{align}
\sigma_{\theta,0}^2
&\sim
\left\langle
\left|
\bm\vartheta_1-\overline{\bm\vartheta}_{\rm box}
\right|^2
\right\rangle \nonumber\\
&=
M_A^4
\left(1-\frac{1}{N}\right),
\label{eq:theta_independent_elements}
\end{align}
and hence
\begin{equation}
\sigma_{\theta,0}
\sim
M_A^2
\left(1-\frac{l_{\rm inj}}{L_{\rm box}}\right)^{1/2}.
\label{eq:theta_box_appendix}
\end{equation}
This independent-element model isolates the scale ordering.  Finite
correlations between neighboring elements change the detailed
dependence on $L_{\rm box}/l_{\rm inj}$.  The
useful physical content is transparent: the common $O(M_A)$ rotation cancels,
the remaining elementary directional variation is $O(M_A^2)$, and averaging
that same population over the box produces the explicit two-scale factor in
equation~(\ref{eq:theta_box_appendix}).  The result also satisfies
$\sigma_{\theta,0}\rightarrow0$ as
$L_{\rm box}\rightarrow l_{\rm inj}$ and
$\sigma_{\theta,0}\sim M_A^2$ for
$L_{\rm box}\gg l_{\rm inj}$.

The same differential $M_A^2$ geometry therefore supplies the natural dispersion against which condensate-induced changes are measured and sets the Q2D gate width for the self-arrest problem.

\subsection{Self-arrest by condensate-induced change of the inter-scale angle}

Without condensate shear, the local Q2D populations at the injection and box scales are statistically nested within the natural distribution of $\theta_{\rm ib}$.  The condensate is different.  It is a retained box-scale flow, approximately Q2D with respect to $\hat{\bm b}_{\rm box}$, and its shear acts across this established scale hierarchy.  For a typical member of the natural angular distribution,
\begin{equation}
\hat{\bm b}_{\rm inj}\!\cdot\!\bm\nabla\bm V_c
\sim
\sigma_{\theta,0}\frac{V_c}{L_{\rm box,\perp}}.
\label{eq:app_arrest_same_operator}
\end{equation}
Over an Alfv\'enic communication time $\tau_{\rm coh}\sim L_{\rm box,\parallel}/V_A$, the cubic-box estimate becomes
\begin{equation}
\delta\theta_c
\sim
\sigma_{\theta,0}\frac{V_c}{V_A}.
\label{eq:app_delta_sh}
\end{equation}
This quantity is the condensate-induced change of the pre-existing cross-scale angular correspondence.

For the Gaussian model used in the main text, the continuing feed is reduced by $\exp[-(\delta\theta_c/\sigma_{\theta,0})^2/2]$.  Exponential or measured non-Gaussian angular statistics give a different crossover shape with the same scaling criterion,
\begin{equation}
\delta\theta_c\sim\sigma_{\theta,0},
\label{eq:app_arrest_gate_condition}
\end{equation}
so that
\begin{equation}
\frac{V_{c,\rm sh}}{V_A}\sim O(1).
\label{eq:app_arrest_amplitude}
\end{equation}
At this threshold the incoming eddies can remain locally Q2D at $l_{\rm inj}$ while no longer communicating efficiently with the box-scale Q2D sector.  LV99 turbulent reconnection renews their magnetic connectivity; the new connections generate finite local parallel gradients, so induction and magnetic tension redirect the attempted feed into finite-$\varkappa_\parallel$, propagating MHD motions and the three-dimensional cascade.  This is a feed-arrest and energy-redirection mechanism, distinct from the earlier finite-box survival condition involving $L_{\rm cas}$.

\section{Viscous Interception and Alternative Viscous Saturation}
\label{sec:q2d_losses}
\label{app:inverse_viscous_cutoff}

Viscosity can affect condensation at two stages.  At injection it can prevent
the Q2D inverse transfer from being launched; this requires
\begin{equation}
 {\rm Re}_{\rm inv,inj}
 \equiv
 \frac{v_{\rm inv,inj}l_{\rm inj}}{\nu}
 \gtrsim1,
\label{eq:Re_inv_inj}
\end{equation}
with $v_{\rm inv,inj}\sim(\varepsilon_{\rm inv,eff}l_{\rm inj})^{1/3}$.
Once launched, ordinary viscosity becomes progressively less important as the
inverse transfer moves to larger perpendicular scales, because
$\gamma_\nu/\gamma_{\rm inv}\propto l_\perp^{-4/3}$.

Viscosity can nevertheless limit the accumulated box-scale flow.  Balancing
box-scale viscous loss against the surviving inverse power gives
\begin{equation}
 V_{c,\nu}
 \sim
 \left(\frac{\varepsilon_{\rm inv,eff}L_{\rm box}^2}{\nu}\right)^{1/2}.
\label{eq:Vc_viscous}
\end{equation}
The physically relevant amplitude is therefore
\begin{equation}
 V_c\sim\min\!\left(V_{c,\rm sh},V_{c,\nu}\right).
\label{eq:Vc_min_diss}
\end{equation}
Thus a viscosity-independent plateau at fixed forcing identifies the
geometrically arrested branch, whereas systematic suppression with increasing
$\nu$ indicates viscous limitation.  At still larger viscosity,
${\rm Re}_{\rm inv,inj}\lesssim1$ and condensation is not launched.

\section{Energy-Ratio Interpolation}
\label{app:energy_ratio_detail}

The quadratic energy trend follows from adding a predominantly kinetic
condensate to an approximately Alfv\'enic three-dimensional component.  In
velocity units for the magnetic fluctuation, $b_{3D}\equiv\delta
B_{3D}/\sqrt{4\pi\rho}$, take $b_{3D}\sim v_{3D}$ and define
$M_A\equiv v_{3D}/V_A$.  Then
\begin{equation}
 \frac{E_B}{E_k}
 \sim
 \frac{M_A^2}{(V_c/V_A)^2+M_A^2}.
\label{eq:energy_ratio_condensate_general}
\end{equation}
When the condensate dominates the kinetic energy and geometrical self-arrest
makes $V_c/V_A$ only weakly dependent on $M_A$, this reduces to the
$E_B/E_k\propto M_A^2$ scaling used in the main text.  Equation~
(\ref{eq:energy_ratio_condensate_general}) describes the condensate-bearing
state in terms of the three-dimensional-component Alfv\'en Mach number.  The
total-velocity Alfv\'en Mach number instead satisfies
\begin{equation}
 M_{A,{\rm tot}}^2
 \sim M_A^2+(V_c/V_A)^2,
\label{eq:MAtot_decomposition}
\end{equation}
and the two Mach numbers differ precisely when the condensate is dynamically
important.

\section{Public-Data Fourier-Space Calculation}
\label{app:public_data_example}
\label{subsec:public_data_analysis}

We analyzed all nine archived snapshots
($\texttt{t\_500}$--$\texttt{t\_900}$) of the public Cho--ENO
\texttt{b1p1} run in CATS \citep{ChoLazarian2003,BurkhartEtAl2020}.  This
weakly compressible $256^3$ run has $M_s\simeq0.7$,
$M_{A,{\rm tot}}\simeq0.7$, mean field along the $x$ direction, and
solenoidal driving centered near $k_f\simeq2.5$. The values below give
rounded means and snapshot-to-snapshot scatter. The global ratio is
$E_B/E_{k,\rho}\simeq0.6\pm0.1$. The $|\boldsymbol{k}|=1$ shell contains
$(10\pm4)\%$ of the velocity variance and $(1.4\pm0.7)\%$ of the
magnetic-fluctuation variance. On that shell, $E_B/E_k\simeq0.07\pm0.03$.
Of the box-scale velocity power, $(95\pm4)\%$ lies in the global
$k_\parallel=0$ plane and $(84\pm12)\%$ is perpendicular to the imposed field.

The public run therefore contains a persistent, predominantly kinetic
box-scale velocity component strongly concentrated in global
$k_\parallel=0$.  This is the predicted Fourier-space signature of the
condensate.  The archive supplies global Fourier diagnostics, while the
local-field Q2D decomposition and nonlinear spectral flux are provided by
the controlled companion simulations.

\bibliographystyle{aasjournal}
\bibliography{references-22}

\end{document}